\documentclass[sigconf,natbib=true,nonacm]{acmart}
\usepackage{amsmath}
\usepackage{booktabs}
\usepackage{multirow}
\usepackage{placeins}
\colorlet{blue}{black}
\definecolor{revisionblue}{RGB}{0,0,0}
\newcommand{\rev}[1]{{\color{revisionblue}#1}}
\newenvironment{revision}{\begingroup\color{revisionblue}}{\par\endgroup}
\setcopyright{none}
\makeatletter
\renewcommand{\@mkauthors@iii}{%
  \global\setbox\mktitle@bx=\vbox{\unvbox\mktitle@bx\par\centering
  \vspace{0.7em}
  {\Large Wenchuan Yang\textsuperscript{1}\quad Bo Yan\textsuperscript{2}\quad
   Suoyi Tan\textsuperscript{1}\quad Xin Lu\textsuperscript{1}\par}
  \vspace{0.4em}
  {\large \textsuperscript{1}National University of Defense Technology\qquad
   \textsuperscript{2}Tsinghua University\par}
  \vspace{0.25em}
  {\normalsize \href{mailto:wenchuanyang97@163.com}{\texttt{wenchuanyang97@163.com}}\qquad
   \href{mailto:xin.lu.lab@outlook.com}{\texttt{xin.lu.lab@outlook.com}}\par}
  \bigskip}}
\makeatother
\title[FedBRIDGE: Dual-Level Graph Expansion for Federated Bundle Recommendation]{Multi-Relational Dependency Recovery via Dual-Level Graph Expansion for Federated Bundle Recommendation}
\begin{document}
\author{Wenchuan Yang}
\author{Bo Yan}
\author{Suoyi Tan}
\author{Xin Lu}
\renewcommand{\shortauthors}{Wenchuan Yang, Bo Yan, Suoyi Tan, and Xin Lu}
\begin{abstract}

Bundle recommendation aims to recommend coherent item sets as a whole, improving user experience and decision efficiency. Despite substantial progress, most existing methods assume centralized access to user--bundle, user--item, and bundle--item relations, largely overlooking privacy protection in real-world applications. Federated recommendation (FedRec) provides a promising paradigm for learning from decentralized data. Yet effective bundle recommendation relies on high-order multi-relational dependencies among users, bundles, and items. In federated settings, user-related relations are distributed across clients, disrupting the cross-relation propagation available to centralized models. This fragmentation creates a distinctive privacy–utility dilemma for federated bundle recommendation: recovering multi-relational dependencies is essential for performance but at the expense of exposing more diverse and fine-grained user signals. To address this dilemma, we propose \textbf{FedBRIDGE}, a privacy-aware \textbf{Fed}erated \textbf{B}undle \textbf{R}ecommendation framework with \textbf{I}ntegrated \textbf{D}ual-Level \textbf{G}raph \textbf{E}xpansion. FedBRIDGE recovers missing multi-relational dependencies \textcolor{blue}{without transmitting raw interactions or explicit user embeddings}. Specifically, we devise a collaborative-guided expansion strategy, which aggregates locally interacted bundles and items into preference proxies. The proxies enable fuzzy membership matching to retrieve collaborative neighbors across isolated clients, thereby recovering missing high-order collaborative dependencies. In parallel, composition-guided expansion derives structurally related neighbors from bundle--item affiliations. We further introduce bundle-level contrastive alignment to preserve semantic consistency during the expansion. \rev{Experiments on three public datasets show that FedBRIDGE consistently outperforms the strongest FedRec baselines, with relative improvements up to \textbf{47.2\%} across all datasets and metrics.}

\end{abstract}
\maketitle
\ifdefined\pdfinfo\pdfinfo{/Author (Wenchuan Yang, Bo Yan, Suoyi Tan, Xin Lu)}\fi

\section{Introduction}

Recommender systems help users navigate the overwhelming amount of online content and products. Beyond recommending individual items, many platforms recommend \emph{bundles} where related items are organized  into coherent units, such as book lists, music playlists, and fashion outfits. Unlike conventional item recommendation, the utility of a bundle depends on both the appeal of its constituent items and the collective intent, style, or usage scenario conveyed by their combination \cite{Cao2017EFM,Chen2019DAM,Jeon2024CoHeat}. Effective bundle recommendation therefore requires jointly modeling user--bundle interactions, user--item interactions, and bundle--item affiliations to capture user preferences at both bundle and item granularities as well as high-order dependencies among users, bundles, and items.

Recent bundle recommendation methods explicitly organize these relations into connected graph or multi-view structures, allowing preference and composition information to propagate across users, bundles, and items \cite{Chang2020BGCN,Ma2022CrossCBR,Ma2024MultiCBR}. Despite the architectural differences, these methods generally assume centralized access to a sufficiently complete user--bundle--item graph. This assumption is difficult to satisfy in privacy-sensitive applications where user--bundle and user--item interactions are distributed across user devices and should not be centrally collected.

Federated recommendation (FedRec) provides a promising paradigm for learning from decentralized interactions while keeping raw user histories on local clients \cite{Ammad2019FCF,Chai2020FedMF}. Existing graph-based FedRec methods attempt to compensate for the collaborative information lost after the global interaction graph is partitioned, for example, by assigning cross-client neighbors, enabling cross-device graph collaboration, or constructing user relations for personalized aggregation \cite{Wu2021FedGNN,Wu2022FedPerGNN,Qu2023SemiDFEGL,Zhang2024GPFedRec}. However, these methods primarily recover collaborative information for item recommendation over user--item relations, neglecting the multi-relational dependencies and multi-level preferences required by bundle recommendation.

\begin{figure}[!t]
\centering
\includegraphics[width=\columnwidth]{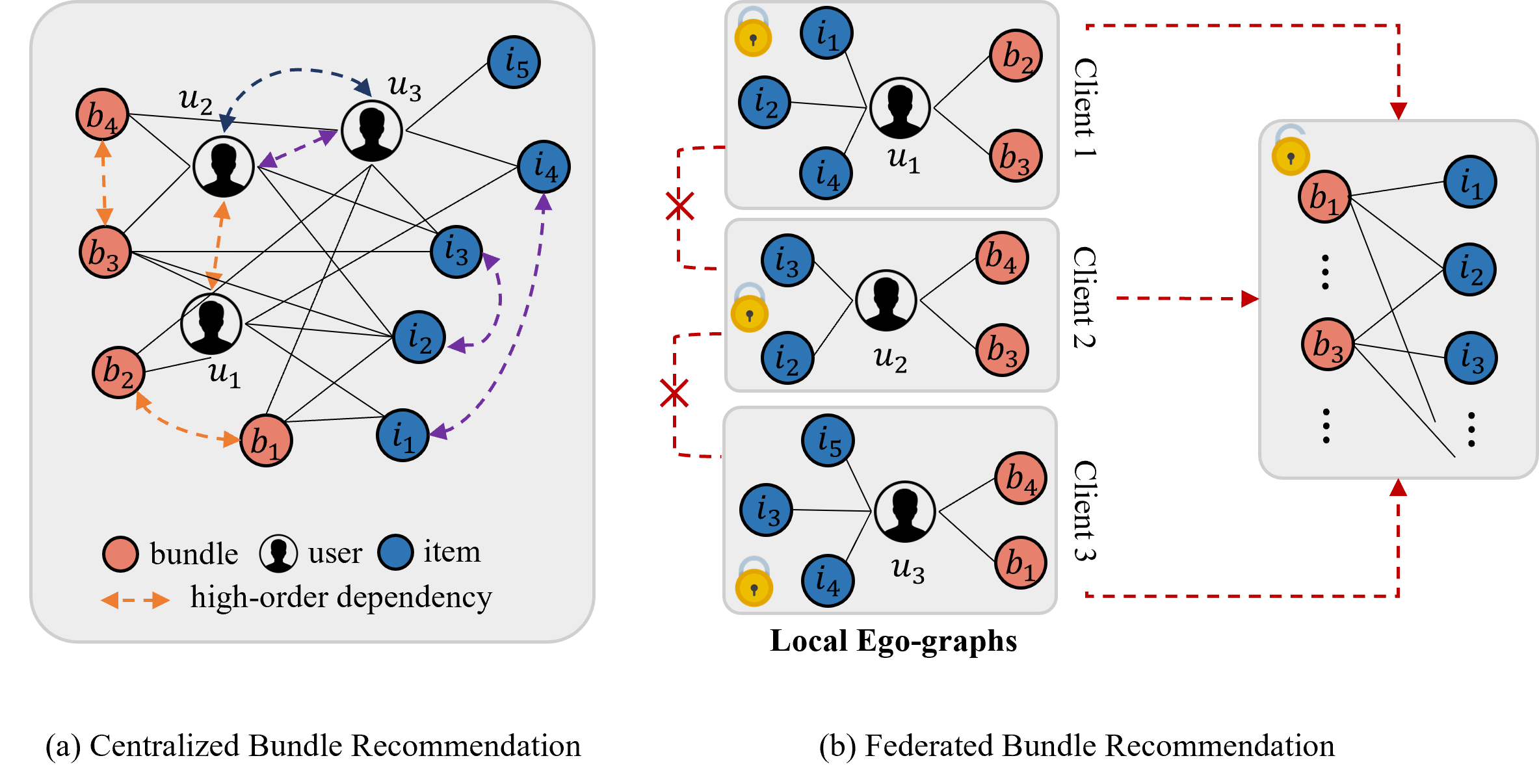}
\caption{Comparisons between centralized and federated bundle recommendation settings.}
\label{fig:intro_setting}
\end{figure}

As illustrated in Figure~\ref{fig:intro_setting}, federating bundle recommendation introduces two challenges. \textbf{First, recovering multi-relational high-order dependencies conflicts with limited user-side disclosure.} Data locality fragments user--bundle and user--item relations, breaking the cross-relation propagation available to centralized models. Recovering these dependencies at both bundle and item granularities calls for richer user-related signals, thereby increasing privacy exposure. \textbf{Second, bundle semantics learned from different relational views may become inconsistent.} Interaction-based and composition-based semantics are learned from sparse local observations and bundle--item affiliations, respectively, and may diverge without effective coordination.

To address these challenges, we propose \textbf{FedBRIDGE}, a privacy-aware \textbf{Fed}erated \textbf{B}undle \textbf{R}ecommendation framework with \textbf{I}ntegrated \textbf{D}ual-Level \textbf{G}raph \textbf{E}xpansion. \textcolor{blue}{Specifically, dual-level refers to two complementary levels of dependency recovery on the local bundle and item ego-graphs. The collaborative level retrieves cross-client relations based on preference proxies, whereas the composition level derives structural similarity from bundle--item affiliations.} The inferred relations are incorporated into local graph learning as weighted pseudo-edges, enriching graph propagation without transmitting raw interactions or explicit user embeddings. FedBRIDGE further introduces bundle-level contrastive alignment to maintain consistency between interaction-based and composition-based bundle representations. Experiments on three public datasets show that FedBRIDGE consistently outperforms the strongest federated baselines.

The main contributions of this work are summarized as follows:
\begin{itemize}
	\item \textcolor{blue}{We formulate federated bundle recommendation as inferring client-specific multi-relational high-order dependencies without directly exposing diverse user signals under federated data locality.}
	\item \textcolor{blue}{We propose FedBRIDGE, whose dual-level graph expansion recovers complementary collaborative and composition dependencies for local graph learning.}
	\item We introduce bundle-level contrastive alignment between interaction-based and composition-based bundle representations to preserve semantic consistency during graph expansion.
	\item Extensive experiments on three public datasets demonstrate the effectiveness of FedBRIDGE over representative federated recommendation baselines.
\end{itemize}

\section{Related Work}

\subsection{Bundle Recommendation}

Bundle recommendation has evolved from exploiting the items within a bundle to explicitly modeling the relations among users, bundles, and items. Early studies use factorization and attention mechanisms to derive bundle representations from their constituent items \cite{Pathak2017Steam,Cao2017EFM,Chen2019DAM}. With the development of graph-based recommendation, BundleNet and BGCN organize user--bundle, user--item, and bundle--item signals into graph structures to propagate bundle- and item-level preferences, establishing a common backbone for subsequent methods that model disentangled intents, hypergraph relations, or denoised high-order dependencies \cite{Deng2020BundleNet,Chang2020BGCN,Zhao2022MIDGN,Avny2022UHBR,Ren2023DGMAE,Tao2025AMCBR}. Recent studies further investigate how different bundle-related views cooperate. CrossCBR aligns the user--bundle and user--item views through contrastive learning, whereas MultiCBR introduces bundle--item affiliation as an independent composition view and coordinates all three views \cite{Ma2022CrossCBR,Zhu2022CLBR,Wu2024DSCBR,Ma2024MultiCBR,Kim2024PET}. BundleGT and LLMCBR additionally enrich bundle representations with bundling strategies and semantic information \cite{Wei2023BundleGT,Liu2025LLMCBR}. Despite their effectiveness, these methods assume centralized access to user-related interactions, which is unavailable when user--bundle and user--item relations are distributed across clients.

\subsection{Federated Recommendation}

Federated recommendation replaces centralized interaction collection with user-as-client collaborative learning, where clients retain their local histories while the server coordinates shared model knowledge \cite{Ammad2019FCF,Chai2020FedMF}. Existing studies mainly improve this paradigm along two directions. Personalized FedRec methods coordinate global knowledge with client-specific preference through personalized scoring, decomposed representations, adaptive aggregation, or preference-aware collaboration \cite{Zhang2023PFedRec,Li2024FedRAP,Zhang2024FedCA,Luo2023PerFedRecPP,CoFedRec2024,Wang2025FedPCL}. Graph-based methods instead focus on collaborative relations lost after the global interaction graph is partitioned: FedGNN and FedPerGNN introduce graph learning into local recommendation, SemiDFEGL augments local ego-graphs through cross-device collaboration, and GPFedRec constructs user relations to guide personalized aggregation \cite{Wu2021FedGNN,Wu2022FedPerGNN,Qu2023SemiDFEGL,Zhang2024GPFedRec}. FedGRec maintains latent user/item embeddings that encode different orders of indirect interactions, uses them as fixed proxies for the missing graph during local training, and lazily updates them during server synchronization \cite{Li2022FedGRec}. These methods primarily target individual items and therefore do not account for the multi-relational structure specific to bundle recommendation. DPFBR makes an initial attempt to extend personalized federated learning to bundle recommendation, but its bundle and item views remain separately modeled without explicitly capturing the interconnected relations among users, bundles, and items \cite{Shen2026DPFBR}. In contrast, FedBRIDGE follows the graph-based bundle recommendation paradigm and recovers multi-relational dependencies at both bundle and item view under federated data locality without transmitting raw interactions.

\section{Methodology}

\subsection{Problem Definition}

Let \(\mathcal U\), \(\mathcal B\), and \(\mathcal I\) denote the sets of users, bundles, and items, respectively. Each user \(u\in\mathcal U\) is treated as a client with private user--bundle and user--item interaction sets \(\mathcal B_u\subset\mathcal B\) and \(\mathcal I_u\subset\mathcal I\). The server maintains the bundle--item affiliation matrix \(A_{BI}\in\{0,1\}^{|\mathcal B|\times|\mathcal I|}\), where \(A_{b,i}=1\) indicates that item \(i\) belongs to bundle \(b\). We use \(A_{b,:}\) and \(A_{:,i}\) to denote the composition vector of bundle \(b\) and the affiliation vector of item \(i\), respectively, and define \(\mathcal I_b=\{i\mid A_{b,i}=1\}\).

{\color{blue}
Accordingly, we formulate federated bundle recommendation as inferring client-specific multi-relational high-order dependencies that are unavailable from each local ego-graph. These inferred dependencies augment local graph learning for ranking unobserved bundles. Formally,
\begin{equation}
	\begin{aligned}
			&\bigl(\mathcal P_u^B,\mathbf w_u^B,
			\mathcal P_u^I,\mathbf w_u^I\bigr)
			=
			\mathcal F_{\mathrm{exp}}
			\bigl(\mathcal B_u,\mathcal I_u,A_{BI};\Theta\bigr),\\
			&\widehat G_u^{UB}
			=
			G_u^{UB}\cup
			\{(u,\tilde b,w_{u,\tilde b})
			\mid\tilde b\in\mathcal P_u^B\},\\
			&\widehat G_u^{UI}
			=
			G_u^{UI}\cup
			\{(u,\tilde i,w_{u,\tilde i})
			\mid\tilde i\in\mathcal P_u^I\},\\
			&\hat y_{u,b}
			=
			\mathcal F_{\mathrm{rank}}
		\bigl(u,b;\widehat G_u^{UB},\widehat G_u^{UI};\Theta\bigr),
	\end{aligned}
\end{equation}
where \(\mathcal F_{\mathrm{exp}}\) infers pseudo bundle and item sets \(\mathcal P_u^B,\mathcal P_u^I\) and their weights \(\mathbf w_u^B,\mathbf w_u^I\). The resulting \(\widehat G_u^{UB}\) and \(\widehat G_u^{UI}\) are local augmented graphs for clients, and \(\mathcal F_{\mathrm{rank}}\) estimates the interaction probability between user $u$ and bundle $b$. }

\subsection{Framework Overview}

\begin{figure*}[t]
\centering
\includegraphics[width=0.88\textwidth]{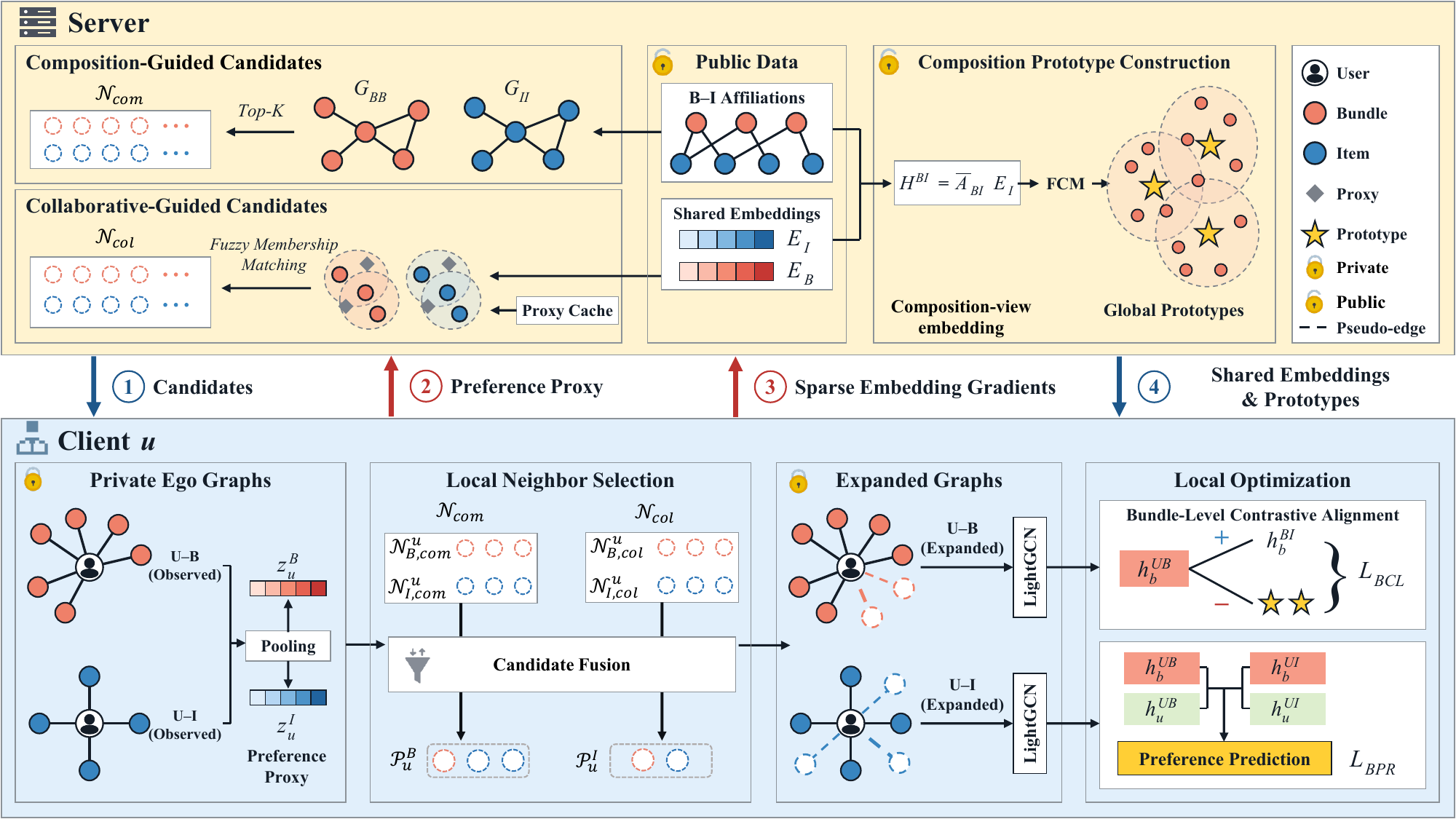}
\caption{Overall framework of FedBRIDGE.}
\Description{The server maintains composition neighborhoods, fuzzy preference matching, and composition prototypes. Clients expand local bundle and item graphs and align bundle representations with local composition keys and selected server prototypes.}
\label{fig:framework}
\end{figure*}

\textcolor{blue}{As illustrated in Figure~\ref{fig:framework}, we develop \textbf{FedBRIDGE} to infer mutli-relational high-order dependencies disrupted by federated data locality. Its dual-level design contains a composition-guided expansion, which derives structural neighbors from bundle--item affiliations, and a collaborative-guided expansion, which retrieves cross-client neighbors using privacy-aware preference proxies. We then fuse the selected candidate neighbors and construct weighted pseudo-edges to augment ego-graphs for multi-view preference learning, followed by bundle-level contrastive alignment between interaction-based and composition-based representations.}

%The remainder of this section details the composition-guided and collaborative-guided expansion modules, followed by multi-view graph learning, model optimization, and privacy analysis.

\subsection{Composition-Guided Graph Expansion}

Bundle--item affiliations provide shareable structural information for identifying compositionally related bundles and items. We exploit this information to expand both views of each client's local ego-graph.

\paragraph{Bundle-view expansion.}
We first construct a bundle similarity graph from bundle--item affiliations:
\begin{equation}
	G_{BB}(b,b')=\cos(A_{b,:},A_{b',:}),
\end{equation}
where \(G_{BB}(b,b')\) measures the composition similarity between bundles \(b\) and \(b'\). For each bundle \(b\), we retain its top-\(K_B\) similar bundles as the structural neighborhood \(\mathcal N_B(b)\). Given client \(u\)'s observed bundle set \(\mathcal B_u\), we aggregate these neighborhoods into the candidate pool
\begin{equation}
	\Omega_{B,com}^{u}
	=
	\left(
	\bigcup_{b\in\mathcal B_u}\mathcal N_B(b)
	\right)
	\setminus\mathcal B_u.
\end{equation}
We then score each candidate \(\tilde b\in\Omega_{B,com}^{u}\) by its accumulated similarity to the observed bundles:
\begin{equation}
	s^{com}_{u,\tilde b}
	=
	\sum_{b\in\mathcal B_u}G_{BB}(b,\tilde b).
\end{equation}
Accordingly, the composition-guided bundle neighbors are selected as
\begin{equation}
	\mathcal N_{B,com}^{u}
	=
	\operatorname{Top}_{k_{B,com}}
	\left(
	\Omega_{B,com}^{u};
	s^{com}_{u,\tilde b}
	\right),
\end{equation}
where \(K_B\) determines the structural neighborhood size of each bundle, while \(k_{B,com}\) controls the number of composition-guided bundle candidates retained for client \(u\).

%\paragraph{Item-view expansion.}
%Analogously, we construct an item similarity graph from bundle-incidence patterns:
%\begin{equation}
%	G_{II}(i,i')
%	=
%	\cos(A_{:,i},A_{:,i'}),
%\end{equation}
%where \(G_{II}(i,i')\) measures how frequently items \(i\) and \(i'\) occur in similar bundles. Let \(\mathcal N_I(i)\) denote the top-\(K_I\) structural neighborhood of item \(i\). The item candidate pool, relevance score, and selected neighbors are defined as
%\begin{equation}
%	\begin{aligned}
%		\Omega_{I,com}^{u}
%		&=
%		\left(
%		\bigcup_{i\in\mathcal I_u}\mathcal N_I(i)
%		\right)
%		\setminus\mathcal I_u,\\
%		s^{com}_{u,\tilde i}
%		&=
%		\sum_{i\in\mathcal I_u}G_{II}(i,\tilde i),\\
%		\mathcal N_{I,com}^{u}
%		&=
%		\operatorname{Top}_{k_{I,com}}
%		\left(
%		\Omega_{I,com}^{u};
%		s^{com}_{u,\tilde i}
%		\right),
%	\end{aligned}
%\end{equation}
%where \(\tilde i\in\Omega_{I,com}^{u}\), \(K_I\) determines the structural neighborhood size, and \(k_{I,com}\) is the item-side candidate budget.

\paragraph{Item-view expansion.}
\textcolor{blue}{Analogously, using
\[
G_{II}(i,i')=\cos(A_{:,i},A_{:,i'}),
\]
we collect candidates from the top-\(K_I\) neighborhoods of locally interacted items excluding \(\mathcal I_u\), and rank each remaining \(\tilde i\) by \(s^{com}_{u,\tilde i}=\sum_{i\in\mathcal I_u}G_{II}(i,\tilde i)\), retaining the top-\(k_{I,com}\) items as \(\mathcal N_{I,com}^{u}\).}

\subsection{Collaborative-Guided Graph Expansion}

Composition-guided expansion captures structural dependencies from bundle composition, but cannot reveal collaborative preferences distributed across clients. We therefore summarize each client's local observations into preference proxies for cross-client neighbor retrieval. Given the shared bundle and item embeddings \(E_B\in\mathbb R^{|\mathcal B|\times d}\) and \(E_I\in\mathbb R^{|\mathcal I|\times d}\), client \(u\) computes
\begin{equation}
	z_u^B
	=
	\frac{1}{|\mathcal B_u|}
	\sum_{b\in\mathcal B_u}E_B[b],
	\qquad
	z_u^I
	=
	\frac{1}{|\mathcal I_u|}
	\sum_{i\in\mathcal I_u}E_I[i],
\end{equation}
where \(z_u^B\) and \(z_u^I\) summarize the bundle- and item-level preferences of client \(u\), respectively.

\paragraph{Bundle-view collaborative matching.}
\rev{The server stacks all bundle-view preference proxies and bundle embeddings into
\[
Z_B=[z_1^B;\ldots;z_{|\mathcal U|}^B;E_B]
\in\mathbb R^{(|\mathcal U|+|\mathcal B|)\times d}.
\]}
Since user preferences and bundle semantics may span multiple latent intents, assigning each vector to a single cluster can overlook potentially relevant relations. We therefore apply fuzzy C-means clustering (FCM) \cite{Bezdek1984FCM} by optimizing
\begin{equation}
	\begin{aligned}
		\min_{\{\mathbf m_r^B\},\{\mu_{x,r}^B\}}
		&\sum_{x\in Z_B}
		\sum_{r=1}^{M_B}
		(\mu_{x,r}^B)^\gamma
		\left\|x-\mathbf m_r^B\right\|_2^2\\
		\text{s.t.}\quad
		&\sum_{r=1}^{M_B}\mu_{x,r}^B=1,
		\qquad
		\mu_{x,r}^B\geq 0,
	\end{aligned}
\end{equation}
where \(M_B\) is the number of bundle-side fuzzy clusters, \(\mathbf m_r^B\) is the \(r\)-th cluster center, \(\mu_{x,r}^B\) is the membership degree of \(x\) in cluster \(r\), and \(\gamma>1\) controls the fuzziness of the assignments.

After convergence, each \(x\in Z_B\) obtains a membership vector
\(\mu_x^B=[\mu_{x,1}^B,\ldots,\mu_{x,M_B}^B]\).
We measure the collaborative proximity between client \(u\) and bundle \(b\) by
\begin{equation}
	r_{u,b}^B
	=
	(\mu_u^B)^\top\mu_b^B,
\end{equation}
where \(\mu_u^B\) and \(\mu_b^B\) correspond to \(z_u^B\) and \(E_B[b]\), respectively.

Membership similarity alone may introduce bundles that share collaborative intents but are inconsistent with the client's observed bundle compositions. We therefore represent bundle \(b\) from its constituent items as
\begin{equation}
	h_b^{BI}
	=
	\frac{1}{|\mathcal I_b|}
	\sum_{i\in\mathcal I_b}E_I[i],
\end{equation}
and summarize client \(u\)'s composition preference by
\begin{equation}
	h_u^{BI}
	=
	\frac{1}{|\mathcal B_u|}
	\sum_{b\in\mathcal B_u}h_b^{BI}.
\end{equation}
For candidate bundle \(\tilde b\), its composition compatibility is defined as
\begin{equation}
	\alpha_{u,\tilde b}^B
	=
	\max\left(
	0,\cos(h_{\tilde b}^{BI},h_u^{BI})
	\right).
\end{equation}
{\color{blue}
We combine collaborative proximity and composition compatibility to select bundle neighbors:
\begin{equation}
	\begin{aligned}
		\Omega_{B,col}^{u}
		&=
		\operatorname{Top}_{\bar k_{B,col}}
		\left(
		\mathcal B;
		r_{u,\tilde b}^{B}
		\right),\\
		s_{u,\tilde b}^{col}
		&=
		r_{u,\tilde b}^B\alpha_{u,\tilde b}^B,\\
		\mathcal N_{B,col}^{u}
		&=
		\operatorname{Top}_{k_{B,col}}
		\left(
		\Omega_{B,col}^{u}\setminus\mathcal B_u;
		s_{u,\tilde b}^{col}
		\right),
	\end{aligned}
\end{equation}
where $\Omega_{B,col}^{u}$ denotes the buffered candidate pool, \(\bar k_{B,col}>k_{B,col}\) is the server-side buffer size and \(k_{B,col}\) is the final collaborative expansion budget. $\setminus\mathcal B_u$ demonstrates that the observed bundles are excluded.}

%\paragraph{Item-view collaborative matching.}
%Analogously, the server constructs
%\begin{equation}
%	Z_I
%	=
%	\left\{
%	\operatorname{Norm}(z_u^I)
%	\right\}_{u\in\mathcal U}
%	\cup
%	\left\{
%	\operatorname{Norm}(E_I[i])
%	\right\}_{i\in\mathcal I}.
%\end{equation}
%Applying the same FCM objective with \(M_I\) clusters gives the item-side membership vectors \(\mu_u^I\) and \(\mu_i^I\). The membership similarity, preference compatibility, collaborative score, and selected item neighbors are
%\begin{equation}
%	\begin{aligned}
%		r_{u,\tilde i}^I
%		&=
%		(\mu_u^I)^\top\mu_{\tilde i}^I,\\
%		\alpha_{u,\tilde i}^I
%		&=
%		\max\left(
%		0,\cos(E_I[\tilde i],z_u^I)
%		\right),\\
%		s_{u,\tilde i}^{col}
%		&=
%		r_{u,\tilde i}^I\alpha_{u,\tilde i}^I,\\
%		\mathcal N_{I,col}^{u}
%		&=
%		\operatorname{Top}_{k_{I,col}}
%		\left(
%		\mathcal I;
%		s_{u,\tilde i}^{col}
%		\right),
%	\end{aligned}
%\end{equation}
%where \(k_{I,col}\) is the item-side collaborative expansion budget.

%\paragraph{Item-view collaborative matching.}
%\textcolor{blue}{Analogously, the server constructs \(Z_I\), applies FCM with \(M_I\) clusters, and returns a buffered pool \(\Omega_{I,col}^{u}\) ranked by membership proximity \((\mu_u^I)^\top\mu_{\tilde i}^I\). Client \(u\) excludes \(\mathcal I_u\), computes \(s^{col}_{u,\tilde i}=(\mu_u^I)^\top\mu_{\tilde i}^I\max(0,\cos(E_I[\tilde i],z_u^I))\), and retains the top-\(k_{I,col}\) items as \(\mathcal N_{I,col}^{u}\).}

\paragraph{Item-view collaborative matching.}
Analogous to bundle-view matching, the server stacks the item-level preference proxies and item embeddings as \(Z_I=[z_1^I;\ldots;z_{|\mathcal U|}^I;E_I]\) and applies FCM with \(M_I\) clusters. Based on the resulting membership vectors, the server computes the membership proximity \(r_{u,\tilde i}^I=(\mu_u^I)^\top\mu_{\tilde i}^I\) and returns the top-\(\bar k_{I,col}\) items as the buffered candidate pool \(\Omega_{I,col}^{u}\). After receiving the pool, client \(u\) removes the locally observed items in \(\mathcal I_u\), re-scores each remaining candidate by
\(s_{u,\tilde i}^{col}=r_{u,\tilde i}^I\max(0,\cos(E_I[\tilde i],z_u^I))\), and retains the top-\(k_{I,col}\) items as \(\mathcal N_{I,col}^{u}\).

\subsection{Local Multi-View Preference Learning}

After obtaining composition-guided and collaborative-guided candidates, each client first fuses the two candidate sources, constructs expanded ego-graphs through weighted pseudo edges, and then performs multi-view preference learning.

\paragraph{Source-wise candidate fusion.}
Composition-guided and collab\-orative-guided candidates are produced by different scoring functions and may have incompatible scales. For candidate bundles, we therefore normalize the scores within each source:
\begin{equation}
	\begin{aligned}
		\bar s^{com}_{u,\tilde b}
		&=
		\frac{s^{com}_{u,\tilde b}}
		{\sum_{\tilde b'\in\mathcal N_{B,com}^{u}}
			s^{com}_{u,\tilde b'}+\epsilon},\\
		\bar s^{col}_{u,\tilde b}
		&=
		\frac{s^{col}_{u,\tilde b}}
		{\sum_{\tilde b'\in\mathcal N_{B,col}^{u}}
			s^{col}_{u,\tilde b'}+\epsilon},
	\end{aligned}
\end{equation}
where \(\epsilon\) prevents numerical instability. The source-wise normalization removes scale discrepancies while preserving the relative importance of candidates within each source.

We then fuse the two neighbor sets and their normalized scores:
\begin{equation}
	\begin{aligned}
		\mathcal P_u^B
		&=
		\mathcal N_{B,com}^{u}
		\cup
		\mathcal N_{B,col}^{u},\\
		s_{u,\tilde b}^{B}
		&=
		\bar s^{com}_{u,\tilde b}
		+
		\bar s^{col}_{u,\tilde b},
		\qquad
		\tilde b\in\mathcal P_u^B,
	\end{aligned}
\end{equation}
where the score from an absent source is set to zero. Analogously, we obtain the fused item set
\(\mathcal P_u^I=\mathcal N_{I,com}^{u}\cup\mathcal N_{I,col}^{u}\)
and its fused score \(s_{u,\tilde i}^{I}\).

\paragraph{Pseudo-edge construction.}
The expanded neighbors represent high-order dependencies reachable through indirect paths in a centralized user--bundle--item graph \cite{Chang2020BGCN,Ma2022CrossCBR,Ma2024MultiCBR}. In graph-based recommendation, LightGCN captures such dependencies through multi-layer propagation, under which the influence of distant neighbors is progressively mediated rather than treated as direct observations \cite{He2020LightGCN}. \textcolor{blue}{In the federated setting, we use weighted pseudo-edges in the augmented ego-graph to partially compensate for unavailable centralized propagation while retaining observed interactions with unit weights.}

For pseudo bundle \(\tilde b\in\mathcal P_u^B\) and pseudo item \(\tilde i\in\mathcal P_u^I\), we define their edge weights as
\begin{equation}
	\begin{aligned}
		w_{u,\tilde b}
		&=
		\rho_B|\mathcal B_u|
		\frac{s_{u,\tilde b}^{B}}
		{\sum_{\tilde b'\in\mathcal P_u^B}
			s_{u,\tilde b'}^{B}+\epsilon},\\
		w_{u,\tilde i}
		&=
		\rho_I|\mathcal I_u|
		\frac{s_{u,\tilde i}^{I}}
		{\sum_{\tilde i'\in\mathcal P_u^I}
			s_{u,\tilde i'}^{I}+\epsilon},
	\end{aligned}
\end{equation}
where \(\rho_B\) and \(\rho_I\) control the total influence of pseudo neighbors relative to the observed interactions in the bundle and item views, respectively, while \(\epsilon\) ensures numerical stability. Client \(u\) then obtains the augmented graphs \(\widehat G_u^{UB}\) and \(\widehat G_u^{UI}\) by adding the weighted pseudo-edges to the observed graphs. These expanded ego-graphs preserve observed first-order preferences while incorporating inferred high-order dependencies for subsequent graph propagation.

\paragraph{Multi-view graph propagation.}
Taking the augmented user--bundle graph as an example, we perform weighted LightGCN propagation \cite{He2020LightGCN} as
\begin{equation}
h_j^{UB,(\ell+1)}
=
\sum_{j'\in\mathcal N_{UB}(j)}
\frac{\omega_{j,j'}^{UB}}
{\sqrt{d_j^{UB}d_{j'}^{UB}}}
h_{j'}^{UB,(\ell)},
\end{equation}
where \(\mathcal N_{UB}(j)\) is the neighborhood of node \(j\), \(\omega_{j,j'}^v\) is the corresponding edge weight, and \(d_j^v \) is its weighted degree. Observed edges have unit weights, while pseudo-edges use \(w_{u,\tilde b}\) or \(w_{u,\tilde i}\).

The final representation aggregates all \(L\) propagation layers:
\begin{equation}
h_j^{UB}
=
\frac{1}{L+1}
\sum_{\ell=0}^{L}h_j^{UB,(\ell)}
\end{equation}
Likewise, applying the same propagation to \(\widehat G_u^{UI}\) yields the user and item representations \(h_u^{UI}\) and \(h_i^{UI}\) from user-item interaction view. We then derive the item-view bundle representation as
\begin{equation}
	h_b^{UI}
	=
	\frac{1}{|\mathcal I_b|}
	\sum_{i\in\mathcal I_b}h_i^{UI}.
\end{equation}

\subsection{Bundle-Level Contrastive Alignment}

\begin{revision}
Pseudo-neighbor expansion enriches local graph learning by incorporating additional collaborative context, but may also cause interaction-based bundle representations to drift away from their underlying composition semantics. To mitigate this effect, we align the bundle-view representation \(h_b^{UB}\), learned from the expanded user--bundle graph, with the composition-view representation \(h_b^{BI}\), derived from the bundle--item graph. Specifically, for each observed interaction \((u,b)\), we treat \((h_b^{UB},h_b^{BI})\) as a positive pair.

To construct composition-level contrastive references without directly using individual bundle representations from other clients as negatives, we generate a set of composition-based prototypes on the server. After federated aggregation, the server computes the composition representations as
\[
H^{BI}=\bar A_{BI}E_I,
\]
where \(\bar A_{BI}\) is the row-normalized bundle--item affiliation matrix, and the \(b\)-th row of \(H^{BI}\) corresponds to \(h_b^{BI}\). We then apply Fuzzy C-Means (FCM) to these representations to obtain \(R\) composition prototypes. Specifically, let \(\mu_{b,r}\) denote the fuzzy membership degree of bundle \(b\) in cluster \(r\). The corresponding prototype is computed as
\begin{equation}
\mathbf c_r=
\frac{\sum_{b\in\mathcal B}\mu_{b,r}^{m}h_b^{BI}}
{\sum_{b\in\mathcal B}\mu_{b,r}^{m}},
\qquad r=1,\ldots,R,
\end{equation}
where \(m\) is the fuzzifier controlling the contribution of membership degrees to prototype estimation. We set \(R=64\) and \(m=2\) in our implementation. The resulting prototype set \(\mathcal C=\{\mathbf c_1,\ldots,\mathbf c_R\}\) summarizes the composition patterns of the bundle catalog and is refreshed as the shared item embeddings evolve.

For each observed bundle \(b\), we sample a set of negative prototypes from the resulting prototype set, denoted by
\begin{equation}
\mathcal C_b^-\subseteq\mathcal C.
\end{equation}
We then define the bundle-level contrastive loss as
\[
\begin{aligned}
D_{u,b}={}&\exp\left(\operatorname{sim}(h_b^{UB},h_b^{BI})/\tau\right)\\
&+\sum_{\mathbf c^-\in\mathcal C_b^-}
\exp\left(\operatorname{sim}(h_b^{UB},\mathbf c^-)/\tau\right),
\end{aligned}
\]
\begin{equation}
\mathcal L_{BCL}(u,b)=
-\log\frac{\exp\left(\operatorname{sim}(h_b^{UB},h_b^{BI})/\tau\right)}{D_{u,b}}.
\end{equation}
Here, \(\operatorname{sim}(\cdot,\cdot)\) denotes cosine similarity, and \(\tau\) is the temperature parameter. The denominator consists of the positive pair and the sampled negative prototypes. The client-side alignment loss is obtained by averaging over its observed bundles:
\begin{equation}
\mathcal L_{BCL}^{u}=\frac{1}{|\mathcal B_u|}
\sum_{b\in\mathcal B_u}\mathcal L_{BCL}(u,b).
\end{equation}
By aligning interaction-based and composition-based bundle representations while contrasting against global composition prototypes, this objective regularizes the expanded graph learning process and helps preserve bundle composition semantics.
\end{revision}

\subsection{Objective Function}

For client \(u\), we combine bundle-view and item-view preference matching to predict its interaction with bundle \(b\):
\begin{equation}
	\hat y_{u,b}
	=
	(h_u^{UB})^\top h_b^{UB}
	+
	(h_u^{UI})^\top h_b^{UI}.
\end{equation}
The two terms measure bundle-level and fine-grained item-level preferences, respectively.

Given an observed bundle \(b^+\in\mathcal B_u\) and a sampled negative bundle \(b^-\notin\mathcal B_u\), we optimize the BPR loss
\begin{equation}
	\mathcal L_{BPR}^{u}
	=
	-\sum_{(b^+,b^-)}
	\log\sigma\!\left(\hat y_{u,b^+}-\hat y_{u,b^-}\right).
\end{equation}
The final local objective combines recommendation, contrastive alignment, and regularization:
\begin{equation}
	\mathcal L^{u}
	=
	\mathcal L_{BPR}^{u}
	+
	\lambda_{cl}\mathcal L_{BCL}^{u}
	+
	\lambda_{\theta}\|\theta_u\|_2^2,
\end{equation}
where \(\lambda_{cl}\) and \(\lambda_{\theta}\) control the contrastive alignment and \(L_2\) regularization, respectively.

In each round, participating clients upload preference proxies for collaborative matching, optimize their expanded local graphs, and return sparse updates of the involved shared bundle/item embeddings, which are aggregated by the server before refreshing the composition representations and bundle prototypes.

\subsection{\rev{Privacy Protection Enhanced FedBRIDGE}}
\label{sec:privacy_extension}
\begin{revision}
Following standard FedRec protocols \cite{Chai2020FedMF,Zhang2023PFedRec}, FedBRIDGE keeps raw user--bundle and user--item interactions, and learned user representations on clients. The server receives \(z_u^B\) and \(z_u^I\) for fuzzy matching and sparse updates to the shared bundle/item embeddings involved in local training. These exchanges preserve raw-interaction locality and avoid explicitly uploading user embeddings. It should be observed that the proxies may still reveal coarse preference information. Thus, to further handle the potential privacy violation, we integrate local differential privacy (LDP) \cite{Zhang2024GPFedRec,Zhang2023PFedRec,Duchi2013LocalPrivacy,Choi2018LocalPrivacy} into our method. Specifically, we provide a privacy-enhanced extension that adds zero-mean Laplace noise to both bundle- and item-side proxies before transmission:
\begin{equation}
\begin{aligned}
\widetilde z_u^v&=z_u^v+\eta_u^v,\qquad v\in\{B,I\},\\
\eta_{u,j}^v&\overset{\mathrm{iid}}{\sim}\operatorname{Laplace}(0,\lambda_{\mathrm p}),
\quad j=1,\ldots,d.
\end{aligned}
\end{equation}
where \(\lambda_{\mathrm p}\) controls the noise scale, with independent noise sampled for each coordinate. The perturbation obscures the preference information carried by the uploaded proxies; a larger \(\lambda_{\mathrm p}\) introduces stronger noise and reduces the fidelity of the exposed preference summaries.
\end{revision}

\subsection{\rev{Complexity Analysis}}
\begin{revision}
We analyze the additional computational overhead introduced by FedBRIDGE in each communication round. Let \(|\mathcal U|\), \(|\mathcal B|\), and \(|\mathcal I|\) represent the numbers of users, bundles, and items, respectively, and let \(T_F\) denote the maximum number of FCM iterations.

\noindent\textbf{Client-side computational complexity.} For each observed bundle, client \(u\) compares its bundle-view representation with the corresponding composition representation and at most \(R\) negative prototypes. These similarity computations for bundle-level contrastive alignment cost \(O(d|\mathcal B_u|R)\) per client.

\noindent\textbf{Server-side computational complexity.} For collaborative-guided expansion, the server clusters cached preference proxies and shared embeddings using FCM. This costs \(O(T_FdM_B(|\mathcal U|+|\mathcal B|))\) in the bundle view and \(O(T_FdM_I(|\mathcal U|+|\mathcal I|))\) in the item view. Matching client and object membership vectors then costs \(O(|\mathcal U||\mathcal B|M_B)\) and \(O(|\mathcal U||\mathcal I|M_I)\), respectively.

For bundle-level contrastive alignment, the server applies FCM to the composition-based bundle representations to construct \(R\) global prototypes at a cost of \(O(T_Fd|\mathcal B|R)\).

FedBRIDGE thus assigns catalog-wide clustering and matching to the server. For a fixed embedding dimension and prototype budget, the alignment cost on each client grows linearly with the number of locally observed bundles.
\end{revision}

\section{Experiments}

\subsection{Experimental Settings}
\noindent\textbf{Datasets.}
\rev{We conduct experiments on three widely used bundle recommendation datasets spanning different application domains, namely Youshu~\cite{Cao2017EFM}, Netease~\cite{Chen2019DAM}, and iFashion~\cite{Chen2019POG}. Youshu treats user-generated book lists as bundles, Netease records user interactions with music playlists, and iFashion comprises outfits composed of individual fashion items. All three datasets provide user--bundle interactions, user--item interactions, and bundle--item affiliations, enabling the evaluation of multi-relational preference learning in federated settings.} Following the preprocessing procedure in prior works~\cite{Zhang2023PFedRec,Zhang2024GPFedRec}, we remove users with few interactions for all three datasets. \rev{Table~\ref{tab:dataset_stats} summarizes the statistics of the processed datasets.}

\begin{table}[!h]
	\centering
	{
		\footnotesize
		\setlength{\tabcolsep}{1.8pt}
		\begin{tabular*}{\columnwidth}{@{\extracolsep{\fill}}lrrrrrrr@{}}
			\toprule
			Dataset & \#U & \#B & \#I & \#U-B & \#B-I & \#U-I & \rev{\#Avg. Size} \\
			\midrule
			Youshu & 2,238 & 4,669 & 13,525 & 46,853 & 144,163 & 53,921 & \rev{30.88} \\
			Netease & 3,437 & 18,784 & 51,794 & 140,419 & 928,022 & 206,335 & \rev{49.40} \\
			iFashion & 4,556 & 26,954 & 33,533 & 340,042 & 93,779 & 455,683 & \rev{3.48} \\
			\bottomrule
		\end{tabular*}
	}
	\caption{Statistics of the experimental datasets. \rev{\#Avg. Size stands for the average bundle size.}}
	\label{tab:dataset_stats}
\end{table}

\begin{table*}[!t]
	\centering
	{
		\small
		\setlength{\tabcolsep}{2.5pt}
		\renewcommand{\arraystretch}{0.92}
		\begin{tabular}{l|rrrr|rrrr|rrrr}
			\toprule
			Model & \multicolumn{4}{c|}{Youshu} & \multicolumn{4}{c|}{Netease} & \multicolumn{4}{c}{iFashion} \\
			& R@20 & R@40 & N@20 & N@40 & R@20 & R@40 & N@20 & N@40 & R@20 & R@40 & N@20 & N@40 \\
			\midrule
			CrossCBR & 0.2849 & 0.3877 & 0.1814 & 0.2122 & 0.0680 & 0.1060 & 0.0535 & 0.0672 & 0.0988 & 0.1443 & 0.1107 & 0.1304 \\
			MultiCBR & 0.2790 & 0.3945 & 0.1805 & 0.2139 & 0.0726 & 0.1115 & 0.0569 & 0.0709 & 0.1190 & 0.1679 & 0.1330 & 0.1548 \\
			BundleGT & 0.2817 & 0.3863 & 0.1771 & 0.2078 & 0.0668 & 0.1097 & 0.0522 & 0.0678 & 0.0730 & 0.1146 & 0.0771 & 0.0958 \\
			\midrule
			FedAvg & 0.1760 & 0.2746 & 0.1028 & 0.1310 & 0.0299 & 0.0538 & 0.0219 & 0.0307 & 0.0176 & 0.0326 & 0.0165 & 0.0235 \\
			FedGNN & 0.1626 & 0.2617 & 0.0966 & 0.1248 & \rev{0.0356} & \rev{0.0604} & \rev{0.0272} & \rev{0.0364} & 0.0243 & 0.0409 & 0.0235 & 0.0311 \\
			FedPCL & 0.1903 & 0.2825 & 0.1154 & 0.1416 & 0.0271 & 0.0470 & 0.0201 & 0.0275 & 0.0203 & 0.0348 & 0.0199 & 0.0266 \\
			\rev{CoFedRec} & \rev{\underline{0.2512}} & \rev{\underline{0.3360}} & \rev{\underline{0.1608}} & \rev{\underline{0.1852}} & \rev{0.0379} & \rev{0.0613} & \rev{0.0295} & \rev{0.0377} & \rev{0.0297} & \rev{\underline{0.0495}} & \rev{0.0302} & \rev{0.0391} \\
			PFedRec & 0.2275 & 0.3061 & 0.1430 & 0.1653 & 0.0277 & 0.0440 & 0.0238 & 0.0292 & \underline{0.0303} & \rev{0.0483} & \underline{0.0326} & \underline{0.0403} \\
			\rev{GPFedRec} & \rev{0.1783} & \rev{0.2543} & \rev{0.1032} & \rev{0.1248} & \rev{0.0215} & \rev{0.0356} & \rev{0.0164} & \rev{0.0215} & \rev{0.0189} & \rev{0.0341} & \rev{0.0192} & \rev{0.0262} \\
			\rev{FedHoG} & \rev{0.2014} & \rev{0.2782} & \rev{0.1278} & \rev{0.1498} & \rev{\underline{0.0513}} & \rev{\underline{0.0835}} & \rev{\underline{0.0397}} & \rev{\underline{0.0515}} & \rev{0.0220} & \rev{0.0367} & \rev{0.0223} & \rev{0.0291} \\
			\rev{F2PGNN} & \rev{0.1871} & \rev{0.2613} & \rev{0.1143} & \rev{0.1358} & \rev{0.0223} & \rev{0.0387} & \rev{0.0167} & \rev{0.0228} & \rev{0.0200} & \rev{0.0340} & \rev{0.0187} & \rev{0.0251} \\
			\textbf{FedBRIDGE} & \textbf{0.2671} & \textbf{0.3683} & \textbf{0.1697} & \textbf{0.1990} & \textbf{0.0531} & \textbf{0.0883} & \textbf{0.0410} & \textbf{0.0539} & \textbf{0.0446} & \textbf{0.0724} & \textbf{0.0452} & \textbf{0.0579} \\
			\midrule
			\rev{Improv.} & \rev{6.3\%} & \rev{9.6\%} & \rev{5.5\%} & \rev{7.5\%} & \rev{3.5\%} & \rev{5.7\%} & \rev{3.3\%} & \rev{4.7\%} & \rev{47.2\%} & \rev{46.3\%} & \rev{38.7\%} & \rev{43.7\%} \\
			\bottomrule
		\end{tabular}
	}
	\caption{Overall performance. The best and second-best federated results are bolded and underlined, respectively.}
	\label{tab:main_results}
\end{table*}

\begin{revision}
\noindent\textbf{Baselines.} We compare FedBRIDGE with the following three groups of representative methods:
\begin{itemize}
\item \textbf{General and Personalized Federated Recommendation.} FedAvg~\cite{McMahan2017FedAvg} averages local model updates to learn a shared global model. PFedRec~\cite{Zhang2023PFedRec} personalizes both scoring functions and item embeddings. FedPCL~\cite{Wang2025FedPCL} exploits structural neighbors for contrastive learning and integrates cluster-specific and global models. CoFedRec~\cite{CoFedRec2024} groups clients by their preferences for item categories and aggregates models within each group.
\item \textbf{Graph-based Federated Recommendation.} To expand local graphs, FedGNN~\cite{Wu2021FedGNN} relies on a trusted third party to identify users who interact with the same items. GPFedRec~\cite{Zhang2024GPFedRec} uses a user relation graph to guide personalized item embedding aggregation. FedHoG~\cite{Xian2026FedHoG} derives homogeneous user--user and item--item graphs from co-interactions to capture collaborative dependencies. F2PGNN~\cite{Agrawal2024F2PGNN} combines anonymous neighbor aggregation with fairness-aware gradient reweighting.
\item \textbf{Centralized Bundle Recommendation.} CrossCBR~\cite{Ma2022CrossCBR} aligns bundle- and item-level preference representations through cross-view contrastive learning. MultiCBR~\cite{Ma2024MultiCBR} models bundle--item affiliations as a separate view and integrates multi-view representations for contrastive learning. BundleGT~\cite{Wei2023BundleGT} uses a graph Transformer to capture bundling strategies and dependencies among constituent items.
\end{itemize}
We train the federated baselines on user--bundle interactions with bundles as prediction targets. For F2PGNN, we replace rating regression with BPR to accommodate implicit feedback. The centralized methods exploit the complete user--bundle, user--item, and bundle--item relations. We exclude DPFBR because its source code was unavailable.
\end{revision}

\noindent\textbf{Experimental Configuration.}
We adopt a full-ranking protocol for evaluation and report the performance by Recall@\(K\) and NDCG@\(K\), where \(K\in\{20,40\}\). For all methods, user--bundle interactions are divided into training, validation, and test sets with a ratio of 7:1:2. 

\noindent\textbf{Implementation Details.} For a fair comparison, we set the embedding dimension \(d=256\) for all methods. \rev{For follow-up training, we use an early-stopping patience of 100 consecutive communication rounds without validation improvement on both Recall@20 and NDCG@20.} The baseline hyperparameters are tuned on the validation set following their official implementations. For our method, we set the learning rate to \(0.1\), the number of LightGCN layers \(L\) is 2, and \(128\) clients participate in each communication round. \rev{For composition-guided expansion, we set \(k_{B,com}=k_{I,com}=10\) on Youshu and Netease, and 5 on iFashion. We retain 10 collaborative candidates for each view, i.e., \(k_{B,col}=k_{I,col}=10\). For bundle-level contrastive alignment, we employ \(R=64\) composition prototypes and set the temperature \(\tau\) and the loss coefficient \(\lambda_{cl}\) to 0.35 and 0.002, respectively. Following the conventional setting of FCM~\cite{Pal1995ClusterValidity}, we fix the fuzzification coefficient \(\gamma\) at 2, which yields inverse-squared-distance memberships and allows each representation to be associated with multiple preference clusters.}

\rev{Besides, we vary \(M_B\) and \(M_I\) independently from 10 to 100 in increments of 10. The expansion budgets for both candidate sources are examined from 2 to 25. We search the pseudo-edge weights \(\rho_B\) and \(\rho_I\) over \(\{0.025,\allowbreak 0.05,\allowbreak 0.075,\allowbreak 0.1,\allowbreak 0.2\}\) and \(\lambda_{cl}\) over \(\{0.001,\allowbreak 0.002,\allowbreak 0.005,\allowbreak 0.01,\allowbreak 0.02,\allowbreak 0.05,\allowbreak 0.1\}\).}

\begin{table}[!t]
\centering
\small
\setlength{\tabcolsep}{2pt}
\renewcommand{\arraystretch}{1.03}
\begin{tabular*}{\columnwidth}{@{\extracolsep{\fill}}lrrrr@{}}
\toprule
Variant & R@20 & R@40 & N@20 & N@40 \\
\midrule
\multicolumn{5}{c}{\textbf{Youshu}} \\
\midrule
w/o Exp. \& Align. & 0.2545 & 0.3492 & 0.1617 & 0.1897 \\
w/o Collab. Exp. & 0.2573 & 0.3559 & 0.1636 & 0.1922 \\
w/o Compos. Exp. & 0.2667 & 0.3670 & 0.1655 & 0.1947 \\
w/o Compos. Filter & 0.2517 & 0.3536 & 0.1563 & 0.1860 \\
w/o Soft Membership & 0.2506 & 0.3563 & 0.1552 & 0.1858 \\
w/o Contrastive & 0.2533 & 0.3563 & 0.1563 & 0.1865 \\
\rev{r/w Cosine} & \rev{0.2600} & \rev{0.3540} & \rev{0.1624} & \rev{0.1898} \\
\midrule
\textbf{FedBRIDGE} & \textbf{0.2671} & \textbf{0.3683} & \textbf{0.1697} & \textbf{0.1990} \\
\midrule
\multicolumn{5}{c}{\textbf{Netease}} \\
\midrule
w/o Exp. \& Align. & 0.0491 & 0.0819 & 0.0378 & 0.0497 \\
w/o Collab. Exp. & 0.0518 & 0.0856 & 0.0394 & 0.0517 \\
w/o Compos. Exp. & 0.0524 & 0.0834 & 0.0401 & 0.0516 \\
w/o Compos. Filter & 0.0499 & 0.0812 & 0.0380 & 0.0495 \\
w/o Soft Membership & 0.0509 & 0.0841 & 0.0398 & 0.0521 \\
w/o Contrastive & 0.0528 & 0.0858 & 0.0409 & 0.0531 \\
\rev{r/w Cosine} & \rev{0.0492} & \rev{0.0805} & \rev{0.0381} & \rev{0.0496} \\
\midrule
\textbf{FedBRIDGE} & \textbf{0.0531} & \textbf{0.0883} & \textbf{0.0410} & \textbf{0.0539} \\
\bottomrule
\end{tabular*}
\caption{\rev{Ablation study on Youshu and Netease.}}
\label{tab:ablation}
\end{table}

\begin{figure*}[!t]
	\centering
	\includegraphics[width=0.95\textwidth]{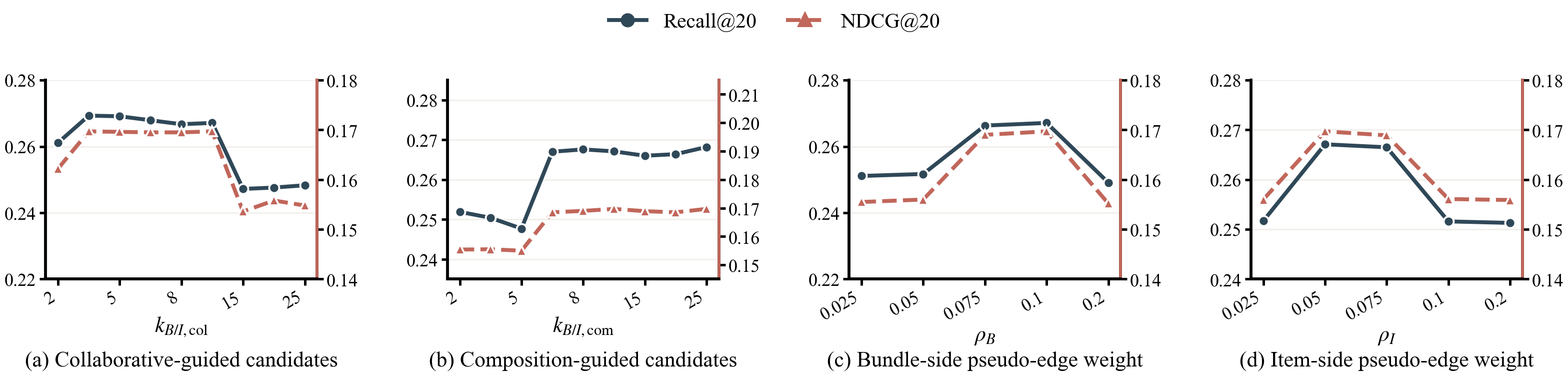}
	\caption{Parameter sensitivity on Youshu dataset.}
	\label{fig:param_expansion}
\end{figure*}

\subsection{Main Results}

\begin{revision}
Table~\ref{tab:main_results} presents the overall performance of FedBRIDGE and the competing methods on three datasets. FedBRIDGE consistently outperforms all federated baselines, achieving relative improvements of up to 47.2\%. We make the following observations.\par
\noindent \textbf{Personalized federated recommendation.} PFedRec substantially outperforms FedAvg on Youshu and iFashion, highlighting the importance of accommodating heterogeneous user preferences. CoFedRec further improves performance on Youshu and Netease by exploiting group-wise collaboration among clients. Nevertheless, the advantages of personalized aggregation vary across datasets, suggesting that personalization alone does not consistently address the loss of collaborative information under federated data locality.

\noindent \textbf{Graph-based federated recommendation.} FedHoG achieves competitive performance, particularly on Netease, demonstrating the potential of exploiting higher-order collaborative relations in federated bundle recommendation. However, GPFedRec consistently underperforms PFedRec across all three datasets. Unlike FedHoG, which constructs homogeneous graphs from observed co-interactions, GPFedRec infers client relations from learned embedding similarities. Under sparse bundle interactions, such similarities may not reliably reflect shared preferences, limiting the effectiveness of graph-guided personalized aggregation. In contrast, FedBRIDGE incorporates collaborative signals through local graph expansion rather than directly constraining personalized embeddings, while leveraging bundle composition to refine neighbor selection.

\noindent \textbf{Contribution of multi-relational modeling.} Although FedBRIDGE incorporates additional relational information, simply introducing these relations does not guarantee superior performance. As shown in Table~\ref{tab:ablation}, the multi-view backbone without expansion and alignment marginally outperforms CoFedRec on Youshu but remains inferior to FedHoG on Netease. Under identical relational inputs, FedBRIDGE improves Recall@20 over this backbone by 4.95\% and 8.15\% on Youshu and Netease, respectively. These results highlight the importance of explicitly exploiting collaborative and compositional dependencies beyond multi-view representation learning.

\noindent \textbf{Comparison with centralized recommendation.} Centralized bundle recommenders generally achieve higher performance by directly exploiting complete interaction graphs. Nevertheless, FedBRIDGE reduces the performance gap between federated and centralized recommendation across all three datasets. The remaining gap is particularly pronounced on iFashion, where bundles contain considerably fewer constituent items, potentially limiting the structural information available for composition-guided expansion.
\end{revision}

\subsection{Ablation Study}
\begin{revision}
To investigate the contribution of individual components in FedBRIDGE, we compare the full model with several variants on Youshu and Netease. Specifically, we consider the following settings:
\begin{itemize}
\item \textbf{(1) FedBRIDGE} serves as the full model.
\item \textbf{(2) w/o Exp. \& Align.} removes both graph expansion and bundle-level contrastive alignment while retaining the multi-view recommendation backbone.
\item \textbf{(3) w/o Collab. Exp.} removes collaborative-guided expansion from both the bundle and item views.
\item \textbf{(4) w/o Compos. Exp.} removes composition-guided expansion from both views.
\item \textbf{(5) w/o Compos. Filter} removes the composition-based refinement of collaborative candidates.
\item \textbf{(6) w/o Soft Membership} replaces fuzzy memberships with hard cluster assignments for collaborative matching.
\item \textbf{(7) w/o Contrastive} removes the bundle-level contrastive objective while retaining both expansion strategies.
\item \textbf{(8) r/w Cosine} replaces fuzzy membership matching with direct cosine similarity between preference proxies and shared embeddings.
\end{itemize}

As shown in Table~\ref{tab:ablation}, FedBRIDGE consistently outperforms the backbone without expansion and alignment, demonstrating the benefits of recovering collaborative dependencies beyond multi-view preference learning. Removing either expansion strategy degrades recommendation performance, suggesting that collaborative preferences and bundle composition provide complementary information for local graph enrichment.

The performance degradation of w/o Compos. Filter further highlights the importance of composition compatibility in collaborative neighbor selection. Moreover, both hard cluster assignment and direct cosine retrieval yield inferior performance to fuzzy membership matching, suggesting that modeling overlapping preference patterns facilitates collaborative retrieval. The improvement over w/o Contrastive, particularly on Youshu, also supports the effectiveness of aligning interaction-based and composition-based bundle representations.
\end{revision}

\subsection{\rev{Effectiveness of Dependency Recovery}}
\begin{figure}[!tb]
\centering
\includegraphics[width=\columnwidth,height=.56\columnwidth,keepaspectratio]{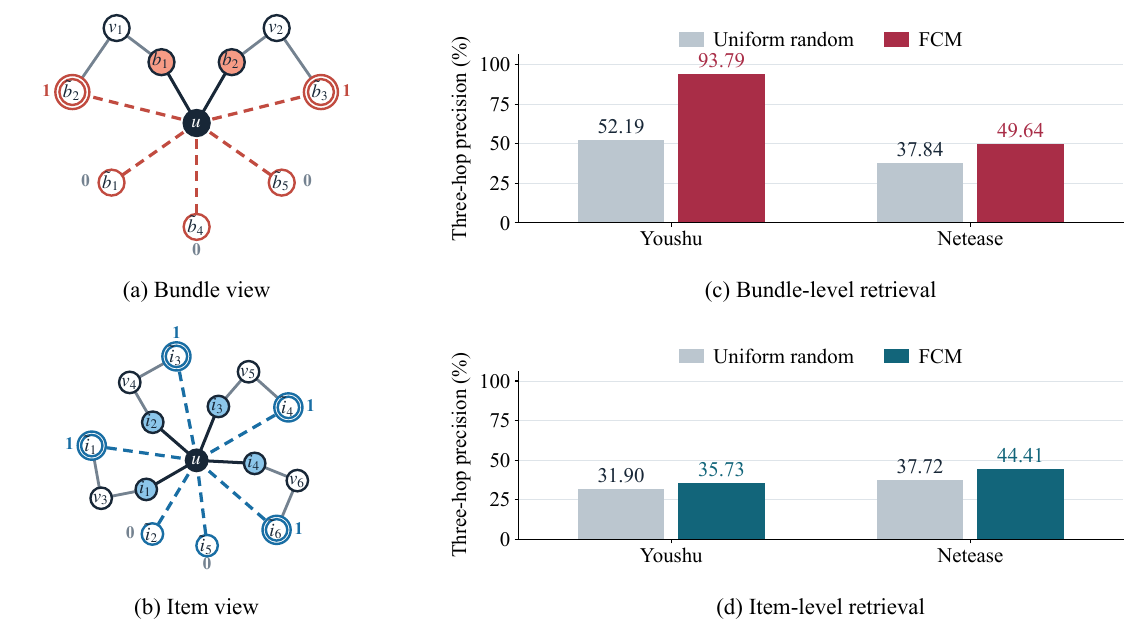}
\caption{\rev{Effectiveness of dependency recovery. (a)--(b) illustrate the recovered neighbors of a client on Netease in the bundle and item views, respectively. Solid lines denote observed interactions, while dashed lines represent inferred pseudo-edges. Labels 1 and 0 indicate whether a retrieved neighbor is reachable within three hops in the centralized interaction graph. (c)--(d) compare the three-hop precision of FCM-based retrieval and uniform random sampling.}}
\Description{Two of five bundle candidates and four of six item candidates are reachable for the example client. FCM exceeds uniform random sampling in both views on Youshu and Netease.}
\label{fig:dependency_recovery}
\end{figure}
{\color{revisionblue}
To investigate whether FedBRIDGE effectively recovers high-order dependencies disrupted by federated data locality, we examine the correspondence between the pseudo-neighbors retrieved and the high-order neighbors in the centralized training graph. Specifically, a retrieved bundle \(\tilde b\) is considered structurally reachable if there exists a three-hop path \(u\rightarrow b\rightarrow v\rightarrow\tilde b\), where \(u\) and \(v\) share an observed bundle \(b\). The same criterion applies to the item view. We define \textbf{three-hop precision} as the proportion of retrieved neighbors satisfying this criterion, averaged across clients. For comparison, we uniformly sample unobserved bundles and items under identical retrieval budgets.

As illustrated in Figures~\ref{fig:dependency_recovery}(a) and~\ref{fig:dependency_recovery}(b), FedBRIDGE identifies previously unobserved bundles and items connected to the target client through other clients, despite having no direct access to their interaction histories. Figures~\ref{fig:dependency_recovery}(c) and~\ref{fig:dependency_recovery}(d) further demonstrate that FCM-based retrieval consistently achieves higher three-hop precision than random sampling across both datasets and views. These results validate that our method can recover cross-client dependencies that are otherwise inaccessible from isolated ego-graphs.\par}

\subsection{Parameter Analysis}
%We further analyze the sensitivity of FedBRGE on Youshu by varying several key hyperparameters. Specifically, \(k_{B,col}\), \(k_{I,col}\), \(k_{B,com}\), and \(k_{I,com}\) control how many pseudo neighbors are selected from collaborative-guided and composition-guided graph expansion. \(\rho_B\) and \(\rho_I\) determine the relative weights of pseudo edges in bundle-view and item-view local graphs, while \(\lambda_{cl}\) controls the strength of bundle-level contrastive alignment.

{\looseness=-1
\noindent\textbf{Number of Expansion Candidates.} \(k_{B,col}\) and \(k_{I,col}\) control the collaborative-guided candidates, while \(k_{B,com}\) and \(k_{I,com}\) control the composition-guided candidates. As shown in Figure~\ref{fig:param_expansion}(a)--(b), collaborative expansion degrades beyond 10 as weaker neighbors are introduced, whereas composition-guided expansion improves and then stabilizes, indicating that collaborative candidates require stricter selection.\par}

{\looseness=-1
\noindent\textbf{Pseudo-Edge Weight.} \(\rho_B\) and \(\rho_I\) control pseudo-edge strengths in the bundle and item views, respectively. As shown in Figure~\ref{fig:param_expansion}(c)--(d), performance peaks at \(\rho_B=0.1\) and \(\rho_I=0.05\) but declines with larger weights; the lower item-side optimum reflects that pseudo items affect bundle prediction indirectly and should therefore contribute more conservatively.\par}

\begin{figure}[t]
\centering
\includegraphics[width=\linewidth]{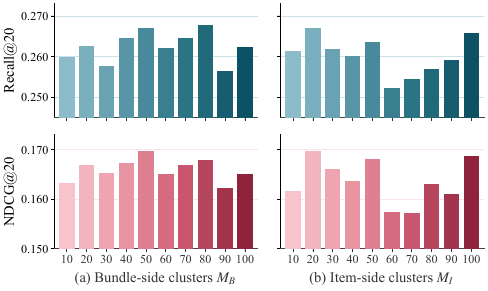}
\caption{\rev{Sensitivity to bundle- and item-side FCM clusters on Youshu.}}
\Description{Four bar charts compare cluster counts from 10 to 100. Bundle-side recall is highest at 80 clusters and NDCG at 50. Both item-side metrics are highest at 20 clusters.}
\label{fig:fcm_clusters}
\end{figure}

\begin{revision}
\noindent\textbf{Number of FCM Clusters.} We vary the bundle- and item-side cluster counts separately while fixing the other side, respectively. Figure~\ref{fig:fcm_clusters} shows a non-monotonic response to clustering granularity. The bundle-side choice \(M_B=50\) provides a favorable Recall@20--NDCG@20 balance, whereas \(M_I=20\) achieves the highest values of both metrics in the item-side. Larger cluster counts do not consistently improve performance, indicating that finer preference partitions are not always more useful for expansion.
\end{revision}

\subsection{\rev{Privacy Protection}}
\begin{revision}
We investigate the sensitivity of FedBRIDGE to the intensity of Laplace noise added to preference proxies. Table~\ref{tab:privacy} reports the results under different noise intensities, with \(\lambda_{\mathrm p}=0\) corresponding to the original FedBRIDGE without perturbation reported in Table~\ref{tab:main_results}.

FedBRIDGE remains competitive under moderate perturbations. In particular, at \(\lambda_{\mathrm p}=0.2\), FedBRIDGE retains over 98\% of its original Recall@20 and NDCG@20 on Youshu while achieving comparable performance on Netease. Both metrics are lower at \(\lambda_{\mathrm p}=0.3\) on both datasets. These results suggest that moderate perturbations can obscure preference proxies while largely preserving recommendation utility.
\end{revision}

\begin{table}[t]
\centering
\begin{revision}
\small
\setlength{\tabcolsep}{2pt}
\renewcommand{\arraystretch}{1.08}
\begin{tabular*}{\columnwidth}{@{\extracolsep{\fill}}llrrrr@{}}
\toprule
\multirow{2}{*}{Dataset} & \multirow{2}{*}{Metric} & \multicolumn{4}{c}{Noise intensity \(\lambda_{\mathrm p}\)} \\
\cmidrule(l){3-6}
 & & 0 & 0.1 & 0.2 & 0.3 \\
\midrule
\multirow{2}{*}{Youshu} & Recall@20 & 0.2671 & 0.2627 & 0.2630 & 0.2599 \\
 & NDCG@20 & 0.1697 & 0.1688 & 0.1664 & 0.1659 \\
\midrule
\multirow{2}{*}{Netease} & Recall@20 & 0.0531 & 0.0543 & 0.0537 & 0.0506 \\
 & NDCG@20 & 0.0410 & 0.0419 & 0.0417 & 0.0386 \\
\bottomrule
\end{tabular*}
\end{revision}
\caption{\rev{Recommendation performance under different noise intensities.}}
\label{tab:privacy}
\end{table}

\subsection{\rev{Convergence Analysis}}
\begin{figure}[!htb]
\centering
\includegraphics[width=\linewidth]{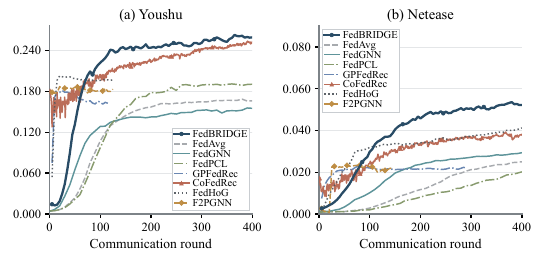}
\caption{\rev{Convergence of FedBRIDGE and federated baselines in terms of Recall@20 over 400 communication rounds.}}
\Description{Test Recall at 20 on Youshu (left) and Netease (right) for FedBRIDGE and seven federated baselines.}
\label{fig:convergence}
\end{figure}

\begin{revision}
We compare the convergence of FedBRIDGE and seven baselines on Youshu and Netease in Figure~\ref{fig:convergence} (PFedRec is omitted due to too few iterations). On Youshu, FedBRIDGE improves gradually during the early training stage and continues to gain in Recall@20 as training proceeds. Compared with methods that achieve rapid initial improvements, its sustained progress is consistent with the refinement of collaborative candidates and composition-based context, which enrich local graph learning beyond the initially available interactions.

On Netease, FedBRIDGE shows a more pronounced improvement after the early training stage and achieves higher Recall@20 than the displayed baselines in later rounds. Together, these results suggest that incorporating complementary preference and composition information supports continued improvement during federated optimization, rather than only accelerating the initial fit to local interactions.
\end{revision}

\FloatBarrier
\section{Conclusion}

{\looseness=-1
\textcolor{blue}{In this work, we formulate federated bundle recommendation as recovering multi-relational high-order dependencies fragmented by federated data locality. To this end, we propose FedBRIDGE, which integrates composition- and collaborative-guided dual-level graph expansion to augment local ego-graphs without transmitting raw interactions or explicit user embeddings. FedBRIDGE incorporates the recovered dependencies as weighted pseudo-edges and aligns interaction-based and composition-based bundle representations to support consistent local graph learning. Experiments on three public datasets demonstrate that FedBRIDGE consistently outperforms representative FedRec baselines, validating the dual-level graph expansion as an effective solution for federated bundle recommendation.}\par}

\bibliographystyle{ACM-Reference-Format}
\bibliography{fedfge,references_additions}

%%% -*-BibTeX-*-
%%% Do NOT edit. File created by BibTeX with style
%%% ACM-Reference-Format-Journals [18-Jan-2012].

\begin{thebibliography}{40}

%%% ====================================================================
%%% NOTE TO THE USER: you can override these defaults by providing
%%% customized versions of any of these macros before the \bibliography
%%% command.  Each of them MUST provide its own final punctuation,
%%% except for \shownote{} and \showURL{}.  The latter two
%%% do not use final punctuation, in order to avoid confusing it with
%%% the Web address.
%%%
%%% To suppress output of a particular field, define its macro to expand
%%% to an empty string, or better, \unskip, like this:
%%%
%%% \newcommand{\showURL}[1]{\unskip}   % LaTeX syntax
%%%
%%% \def \showURL #1{\unskip}           % plain TeX syntax
%%%
%%% ====================================================================

\ifx \showCODEN    \undefined \def \showCODEN     #1{\unskip}     \fi
\ifx \showISBNx    \undefined \def \showISBNx     #1{\unskip}     \fi
\ifx \showISBNxiii \undefined \def \showISBNxiii  #1{\unskip}     \fi
\ifx \showISSN     \undefined \def \showISSN      #1{\unskip}     \fi
\ifx \showLCCN     \undefined \def \showLCCN      #1{\unskip}     \fi
\ifx \shownote     \undefined \def \shownote      #1{#1}          \fi
\ifx \showarticletitle \undefined \def \showarticletitle #1{#1}   \fi
\ifx \showURL      \undefined \def \showURL       {\relax}        \fi
% The following commands are used for tagged output and should be
% invisible to TeX
\providecommand\bibfield[2]{#2}
\providecommand\bibinfo[2]{#2}
\providecommand\natexlab[1]{#1}
\providecommand\showeprint[2][]{arXiv:#2}

\bibitem[Agrawal et~al\mbox{.}(2024)]%
        {Agrawal2024F2PGNN}
\bibfield{author}{\bibinfo{person}{Nimesh Agrawal}, \bibinfo{person}{Anuj~Kumar
  Sirohi}, \bibinfo{person}{Sandeep Kumar}, {and} \bibinfo{person}{Jayadeva}.}
  \bibinfo{year}{2024}\natexlab{}.
\newblock \showarticletitle{No Prejudice! Fair Federated Graph Neural Networks
  for Personalized Recommendation}. In \bibinfo{booktitle}{\emph{Proceedings of
  the AAAI Conference on Artificial Intelligence}}, Vol.~\bibinfo{volume}{38}.
  \bibinfo{pages}{10775--10783}.
\newblock
\href{https://doi.org/10.1609/aaai.v38i10.28950}{doi:\nolinkurl{10.1609/aaai.v38i10.28950}}


\bibitem[{Ammad-ud-din} et~al\mbox{.}(2019)]%
        {Ammad2019FCF}
\bibfield{author}{\bibinfo{person}{Muhammad {Ammad-ud-din}},
  \bibinfo{person}{Elena Ivannikova}, \bibinfo{person}{Suleiman~A. Khan},
  \bibinfo{person}{Were Oyomno}, \bibinfo{person}{Qiang Fu},
  \bibinfo{person}{Kuan~Eeik Tan}, {and} \bibinfo{person}{Adrian Flanagan}.}
  \bibinfo{year}{2019}\natexlab{}.
\newblock \showarticletitle{Federated Collaborative Filtering for
  Privacy-Preserving Personalized Recommendation System}.
\newblock \bibinfo{journal}{\emph{arXiv preprint arXiv:1901.09888}}
  (\bibinfo{year}{2019}).
\newblock


\bibitem[Avny and Zelnik-Manor(2022)]%
        {Avny2022UHBR}
\bibfield{author}{\bibinfo{person}{Brosh Avny} {and} \bibinfo{person}{Lihi
  Zelnik-Manor}.} \bibinfo{year}{2022}\natexlab{}.
\newblock \showarticletitle{Unifying Multi-associations through Hypergraph for
  Bundle Recommendation}. In \bibinfo{booktitle}{\emph{Proceedings of the 16th
  ACM Conference on Recommender Systems}}. \bibinfo{pages}{87--96}.
\newblock
\href{https://doi.org/10.1145/3523227.3546754}{doi:\nolinkurl{10.1145/3523227.3546754}}


\bibitem[Bezdek et~al\mbox{.}(1984)]%
        {Bezdek1984FCM}
\bibfield{author}{\bibinfo{person}{James~C. Bezdek}, \bibinfo{person}{Robert
  Ehrlich}, {and} \bibinfo{person}{William Full}.}
  \bibinfo{year}{1984}\natexlab{}.
\newblock \showarticletitle{{FCM}: The Fuzzy C-Means Clustering Algorithm}.
\newblock \bibinfo{journal}{\emph{Computers \& Geosciences}}
  \bibinfo{volume}{10}, \bibinfo{number}{2-3} (\bibinfo{year}{1984}),
  \bibinfo{pages}{191--203}.
\newblock
\href{https://doi.org/10.1016/0098-3004(84)90020-7}{doi:\nolinkurl{10.1016/0098-3004(84)90020-7}}


\bibitem[Cao et~al\mbox{.}(2017)]%
        {Cao2017EFM}
\bibfield{author}{\bibinfo{person}{Da Cao}, \bibinfo{person}{Liqiang Nie},
  \bibinfo{person}{Xiangnan He}, \bibinfo{person}{Xiaochi Wei},
  \bibinfo{person}{Shunzhi Zhu}, \bibinfo{person}{Shunxiang Wu}, {and}
  \bibinfo{person}{Tat{-}Seng Chua}.} \bibinfo{year}{2017}\natexlab{}.
\newblock \showarticletitle{Embedding Factorization Models for Jointly
  Recommending Items and User Generated Lists}. In
  \bibinfo{booktitle}{\emph{Proceedings of the 40th International ACM SIGIR
  Conference on Research and Development in Information Retrieval}}.
  \bibinfo{pages}{585--594}.
\newblock
\href{https://doi.org/10.1145/3077136.3080779}{doi:\nolinkurl{10.1145/3077136.3080779}}


\bibitem[Chai et~al\mbox{.}(2021)]%
        {Chai2020FedMF}
\bibfield{author}{\bibinfo{person}{Di Chai}, \bibinfo{person}{Leye Wang},
  \bibinfo{person}{Kai Chen}, {and} \bibinfo{person}{Qiang Yang}.}
  \bibinfo{year}{2021}\natexlab{}.
\newblock \showarticletitle{Secure Federated Matrix Factorization}.
\newblock \bibinfo{journal}{\emph{IEEE Intelligent Systems}}
  \bibinfo{volume}{36}, \bibinfo{number}{5} (\bibinfo{year}{2021}),
  \bibinfo{pages}{11--20}.
\newblock
\href{https://doi.org/10.1109/MIS.2020.3014880}{doi:\nolinkurl{10.1109/MIS.2020.3014880}}


\bibitem[Chang et~al\mbox{.}(2020)]%
        {Chang2020BGCN}
\bibfield{author}{\bibinfo{person}{Jianxin Chang}, \bibinfo{person}{Chen Gao},
  \bibinfo{person}{Xiangnan He}, \bibinfo{person}{Depeng Jin}, {and}
  \bibinfo{person}{Yong Li}.} \bibinfo{year}{2020}\natexlab{}.
\newblock \showarticletitle{Bundle Recommendation with Graph Convolutional
  Networks}. In \bibinfo{booktitle}{\emph{Proceedings of the 43rd International
  ACM SIGIR Conference on Research and Development in Information Retrieval}}.
  \bibinfo{pages}{1673--1676}.
\newblock
\href{https://doi.org/10.1145/3397271.3401198}{doi:\nolinkurl{10.1145/3397271.3401198}}


\bibitem[Chen et~al\mbox{.}(2019a)]%
        {Chen2019DAM}
\bibfield{author}{\bibinfo{person}{Liang Chen}, \bibinfo{person}{Yang Liu},
  \bibinfo{person}{Xiangnan He}, \bibinfo{person}{Lianli Gao}, {and}
  \bibinfo{person}{Zibin Zheng}.} \bibinfo{year}{2019}\natexlab{a}.
\newblock \showarticletitle{Matching User with Item Set: Collaborative Bundle
  Recommendation with Deep Attention Network}. In
  \bibinfo{booktitle}{\emph{Proceedings of the 28th International Joint
  Conference on Artificial Intelligence}}. \bibinfo{pages}{2095--2101}.
\newblock
\href{https://doi.org/10.24963/ijcai.2019/290}{doi:\nolinkurl{10.24963/ijcai.2019/290}}


\bibitem[Chen et~al\mbox{.}(2019b)]%
        {Chen2019POG}
\bibfield{author}{\bibinfo{person}{Xiaolin Chen}, \bibinfo{person}{Xuemeng
  Song}, \bibinfo{person}{Fuli Feng}, \bibinfo{person}{Lin Liu},
  \bibinfo{person}{Jinhui Tang}, {and} \bibinfo{person}{Liqiang Nie}.}
  \bibinfo{year}{2019}\natexlab{b}.
\newblock \showarticletitle{{POG}: Personalized Outfit Generation for Fashion
  Recommendation at {Alibaba iFashion}}. In
  \bibinfo{booktitle}{\emph{Proceedings of the 25th ACM SIGKDD International
  Conference on Knowledge Discovery and Data Mining}}.
  \bibinfo{pages}{2662--2670}.
\newblock
\href{https://doi.org/10.1145/3292500.3330652}{doi:\nolinkurl{10.1145/3292500.3330652}}


\bibitem[Choi et~al\mbox{.}(2018)]%
        {Choi2018LocalPrivacy}
\bibfield{author}{\bibinfo{person}{Woo-Seok Choi}, \bibinfo{person}{Matthew
  Tomei}, \bibinfo{person}{Jose Rodrigo~Sanchez Vicarte},
  \bibinfo{person}{Pavan~Kumar Hanumolu}, {and} \bibinfo{person}{Rakesh
  Kumar}.} \bibinfo{year}{2018}\natexlab{}.
\newblock \showarticletitle{Guaranteeing Local Differential Privacy on
  Ultra-Low-Power Systems}. In \bibinfo{booktitle}{\emph{Proceedings of the
  45th Annual International Symposium on Computer Architecture}}
  \emph{(\bibinfo{series}{ISCA '18})}. \bibinfo{publisher}{IEEE Press},
  \bibinfo{pages}{561--574}.
\newblock
\href{https://doi.org/10.1109/ISCA.2018.00053}{doi:\nolinkurl{10.1109/ISCA.2018.00053}}


\bibitem[Deng et~al\mbox{.}(2020)]%
        {Deng2020BundleNet}
\bibfield{author}{\bibinfo{person}{Qilin Deng}, \bibinfo{person}{Kai Wang},
  \bibinfo{person}{Minghao Zhao}, \bibinfo{person}{Zhene Zou},
  \bibinfo{person}{Runze Wu}, \bibinfo{person}{Jianrong Tao},
  \bibinfo{person}{Changjie Fan}, {and} \bibinfo{person}{Liang Chen}.}
  \bibinfo{year}{2020}\natexlab{}.
\newblock \showarticletitle{Personalized Bundle Recommendation in Online
  Games}. In \bibinfo{booktitle}{\emph{Proceedings of the 29th ACM
  International Conference on Information and Knowledge Management}}.
  \bibinfo{pages}{2381--2388}.
\newblock
\href{https://doi.org/10.1145/3340531.3412734}{doi:\nolinkurl{10.1145/3340531.3412734}}


\bibitem[Duchi et~al\mbox{.}(2013)]%
        {Duchi2013LocalPrivacy}
\bibfield{author}{\bibinfo{person}{John~C. Duchi}, \bibinfo{person}{Michael~I.
  Jordan}, {and} \bibinfo{person}{Martin~J. Wainwright}.}
  \bibinfo{year}{2013}\natexlab{}.
\newblock \showarticletitle{Local Privacy and Statistical Minimax Rates}. In
  \bibinfo{booktitle}{\emph{Proceedings of the 54th Annual IEEE Symposium on
  Foundations of Computer Science}}. \bibinfo{pages}{429--438}.
\newblock


\bibitem[He et~al\mbox{.}(2020)]%
        {He2020LightGCN}
\bibfield{author}{\bibinfo{person}{Xiangnan He}, \bibinfo{person}{Kuan Deng},
  \bibinfo{person}{Xiang Wang}, \bibinfo{person}{Yan Li},
  \bibinfo{person}{Yong{-}Dong Zhang}, {and} \bibinfo{person}{Meng Wang}.}
  \bibinfo{year}{2020}\natexlab{}.
\newblock \showarticletitle{{LightGCN}: Simplifying and Powering Graph
  Convolution Network for Recommendation}. In
  \bibinfo{booktitle}{\emph{Proceedings of the 43rd International ACM SIGIR
  Conference on Research and Development in Information Retrieval}}.
  \bibinfo{pages}{639--648}.
\newblock
\href{https://doi.org/10.1145/3397271.3401063}{doi:\nolinkurl{10.1145/3397271.3401063}}


\bibitem[He et~al\mbox{.}(2024)]%
        {CoFedRec2024}
\bibfield{author}{\bibinfo{person}{Xinrui He}, \bibinfo{person}{Shuo Liu},
  \bibinfo{person}{Jacky Keung}, {and} \bibinfo{person}{Jingrui He}.}
  \bibinfo{year}{2024}\natexlab{}.
\newblock \showarticletitle{Co-clustering for Federated Recommender System}. In
  \bibinfo{booktitle}{\emph{Proceedings of the ACM Web Conference 2024}}.
  \bibinfo{pages}{3821--3832}.
\newblock
\href{https://doi.org/10.1145/3589334.3645626}{doi:\nolinkurl{10.1145/3589334.3645626}}


\bibitem[Jeon et~al\mbox{.}(2024)]%
        {Jeon2024CoHeat}
\bibfield{author}{\bibinfo{person}{Hyunsik Jeon}, \bibinfo{person}{Jong eun
  Lee}, \bibinfo{person}{Jeongin Yun}, {and} \bibinfo{person}{U Kang}.}
  \bibinfo{year}{2024}\natexlab{}.
\newblock \showarticletitle{Cold-start Bundle Recommendation via
  Popularity-based Coalescence and Curriculum Heating}. In
  \bibinfo{booktitle}{\emph{Proceedings of the ACM Web Conference 2024}}.
  \bibinfo{pages}{3375--3386}.
\newblock
\href{https://doi.org/10.1145/3589334.3645377}{doi:\nolinkurl{10.1145/3589334.3645377}}


\bibitem[Kim et~al\mbox{.}(2024)]%
        {Kim2024PET}
\bibfield{author}{\bibinfo{person}{Kyungho Kim}, \bibinfo{person}{Sunwoo Kim},
  \bibinfo{person}{Geon Lee}, {and} \bibinfo{person}{Kijung Shin}.}
  \bibinfo{year}{2024}\natexlab{}.
\newblock \showarticletitle{Towards Better Utilization of Multiple Views for
  Bundle Recommendation}. In \bibinfo{booktitle}{\emph{Proceedings of the 33rd
  ACM International Conference on Information and Knowledge Management}}.
  \bibinfo{pages}{3827--3831}.
\newblock
\href{https://doi.org/10.1145/3627673.3680003}{doi:\nolinkurl{10.1145/3627673.3680003}}


\bibitem[Li and Huang(2022)]%
        {Li2022FedGRec}
\bibfield{author}{\bibinfo{person}{Junyi Li} {and} \bibinfo{person}{Heng
  Huang}.} \bibinfo{year}{2022}\natexlab{}.
\newblock \showarticletitle{{FedGRec}: Federated Graph Recommender System with
  Lazy Update of Latent Embeddings}.
\newblock \bibinfo{journal}{\emph{arXiv preprint arXiv:2210.13686}}
  (\bibinfo{year}{2022}).
\newblock


\bibitem[Li et~al\mbox{.}(2024)]%
        {Li2024FedRAP}
\bibfield{author}{\bibinfo{person}{Zhiwei Li}, \bibinfo{person}{Guodong Long},
  {and} \bibinfo{person}{Tianyi Zhou}.} \bibinfo{year}{2024}\natexlab{}.
\newblock \showarticletitle{Federated Recommendation with Additive
  Personalization}. In \bibinfo{booktitle}{\emph{Proceedings of the Twelfth
  International Conference on Learning Representations}}.
\newblock


\bibitem[Liu et~al\mbox{.}(2025)]%
        {Liu2025LLMCBR}
\bibfield{author}{\bibinfo{person}{Shiqin Liu}, \bibinfo{person}{Chaozhuo Li},
  \bibinfo{person}{Minjun Zhao}, \bibinfo{person}{Litian Zhang}, {and}
  \bibinfo{person}{Jiajun Bu}.} \bibinfo{year}{2025}\natexlab{}.
\newblock \showarticletitle{{LLMCBR}: Large Language Model-based Multi-view and
  Multi-grained Learning for Bundle Recommendation}. In
  \bibinfo{booktitle}{\emph{Proceedings of the 34th ACM International
  Conference on Information and Knowledge Management}}.
  \bibinfo{pages}{1892--1903}.
\newblock
\href{https://doi.org/10.1145/3746252.3761078}{doi:\nolinkurl{10.1145/3746252.3761078}}


\bibitem[Luo et~al\mbox{.}(2024)]%
        {Luo2023PerFedRecPP}
\bibfield{author}{\bibinfo{person}{Sichun Luo}, \bibinfo{person}{Yuanzhang
  Xiao}, \bibinfo{person}{Xinyi Zhang}, \bibinfo{person}{Yang Liu},
  \bibinfo{person}{Wenbo Ding}, {and} \bibinfo{person}{Linqi Song}.}
  \bibinfo{year}{2024}\natexlab{}.
\newblock \showarticletitle{{PerFedRec++}: Enhancing Personalized Federated
  Recommendation with Self-Supervised Pre-Training}.
\newblock \bibinfo{journal}{\emph{ACM Transactions on Intelligent Systems and
  Technology}} \bibinfo{volume}{15}, \bibinfo{number}{5}
  (\bibinfo{year}{2024}), \bibinfo{pages}{1--24}.
\newblock
\href{https://doi.org/10.1145/3664927}{doi:\nolinkurl{10.1145/3664927}}


\bibitem[Ma et~al\mbox{.}(2024)]%
        {Ma2024MultiCBR}
\bibfield{author}{\bibinfo{person}{Yunshan Ma}, \bibinfo{person}{Yingzhi He},
  \bibinfo{person}{Xiang Wang}, \bibinfo{person}{Yinwei Wei},
  \bibinfo{person}{Xiaoyu Du}, \bibinfo{person}{Yuyangzi Fu}, {and}
  \bibinfo{person}{Tat{-}Seng Chua}.} \bibinfo{year}{2024}\natexlab{}.
\newblock \showarticletitle{{MultiCBR}: Multi-view Contrastive Learning for
  Bundle Recommendation}.
\newblock \bibinfo{journal}{\emph{ACM Transactions on Information Systems}}
  \bibinfo{volume}{42}, \bibinfo{number}{4} (\bibinfo{year}{2024}),
  \bibinfo{pages}{100:1--100:23}.
\newblock
\href{https://doi.org/10.1145/3640810}{doi:\nolinkurl{10.1145/3640810}}


\bibitem[Ma et~al\mbox{.}(2022)]%
        {Ma2022CrossCBR}
\bibfield{author}{\bibinfo{person}{Yunshan Ma}, \bibinfo{person}{Yingzhi He},
  \bibinfo{person}{An Zhang}, \bibinfo{person}{Xiang Wang}, {and}
  \bibinfo{person}{Tat{-}Seng Chua}.} \bibinfo{year}{2022}\natexlab{}.
\newblock \showarticletitle{{CrossCBR}: Cross-view Contrastive Learning for
  Bundle Recommendation}. In \bibinfo{booktitle}{\emph{Proceedings of the 28th
  ACM SIGKDD Conference on Knowledge Discovery and Data Mining}}.
  \bibinfo{pages}{1233--1241}.
\newblock
\href{https://doi.org/10.1145/3534678.3539229}{doi:\nolinkurl{10.1145/3534678.3539229}}


\bibitem[McMahan et~al\mbox{.}(2017)]%
        {McMahan2017FedAvg}
\bibfield{author}{\bibinfo{person}{Brendan McMahan}, \bibinfo{person}{Eider
  Moore}, \bibinfo{person}{Daniel Ramage}, \bibinfo{person}{Seth Hampson},
  {and} \bibinfo{person}{Blaise~Ag{\"{u}}era y Arcas}.}
  \bibinfo{year}{2017}\natexlab{}.
\newblock \showarticletitle{Communication-Efficient Learning of Deep Networks
  from Decentralized Data}. In \bibinfo{booktitle}{\emph{Proceedings of the
  20th International Conference on Artificial Intelligence and Statistics}}.
  \bibinfo{pages}{1273--1282}.
\newblock


\bibitem[Pal and Bezdek(1995)]%
        {Pal1995ClusterValidity}
\bibfield{author}{\bibinfo{person}{Nikhil~R. Pal} {and}
  \bibinfo{person}{James~C. Bezdek}.} \bibinfo{year}{1995}\natexlab{}.
\newblock \showarticletitle{On Cluster Validity for the Fuzzy C-Means Model}.
\newblock \bibinfo{journal}{\emph{IEEE Transactions on Fuzzy Systems}}
  \bibinfo{volume}{3}, \bibinfo{number}{3} (\bibinfo{year}{1995}),
  \bibinfo{pages}{370--379}.
\newblock
\href{https://doi.org/10.1109/91.413225}{doi:\nolinkurl{10.1109/91.413225}}


\bibitem[Pathak et~al\mbox{.}(2017)]%
        {Pathak2017Steam}
\bibfield{author}{\bibinfo{person}{Apurva Pathak}, \bibinfo{person}{Kshitiz
  Gupta}, {and} \bibinfo{person}{Julian McAuley}.}
  \bibinfo{year}{2017}\natexlab{}.
\newblock \showarticletitle{Generating and Personalizing Bundle Recommendations
  on Steam}. In \bibinfo{booktitle}{\emph{Proceedings of the 40th International
  ACM SIGIR Conference on Research and Development in Information Retrieval}}.
  \bibinfo{pages}{1073--1076}.
\newblock
\href{https://doi.org/10.1145/3077136.3080724}{doi:\nolinkurl{10.1145/3077136.3080724}}


\bibitem[Qu et~al\mbox{.}(2023)]%
        {Qu2023SemiDFEGL}
\bibfield{author}{\bibinfo{person}{Liang Qu}, \bibinfo{person}{Ningzhi Tang},
  \bibinfo{person}{Ruiqi Zheng}, \bibinfo{person}{Quoc Viet~Hung Nguyen},
  \bibinfo{person}{Zi Huang}, \bibinfo{person}{Yuhui Shi}, {and}
  \bibinfo{person}{Hongzhi Yin}.} \bibinfo{year}{2023}\natexlab{}.
\newblock \showarticletitle{Semi-decentralized Federated Ego Graph Learning for
  Recommendation}. In \bibinfo{booktitle}{\emph{Proceedings of the ACM Web
  Conference 2023}}. \bibinfo{pages}{339--348}.
\newblock
\href{https://doi.org/10.1145/3543507.3583337}{doi:\nolinkurl{10.1145/3543507.3583337}}


\bibitem[Ren et~al\mbox{.}(2023)]%
        {Ren2023DGMAE}
\bibfield{author}{\bibinfo{person}{Yuyang Ren}, \bibinfo{person}{Haonan Zhang},
  \bibinfo{person}{Luoyi Fu}, \bibinfo{person}{Xinbing Wang}, {and}
  \bibinfo{person}{Chenghu Zhou}.} \bibinfo{year}{2023}\natexlab{}.
\newblock \showarticletitle{Distillation-enhanced Graph Masked Autoencoders for
  Bundle Recommendation}. In \bibinfo{booktitle}{\emph{Proceedings of the 46th
  International ACM SIGIR Conference on Research and Development in Information
  Retrieval}}. \bibinfo{pages}{1660--1669}.
\newblock
\href{https://doi.org/10.1145/3539618.3591666}{doi:\nolinkurl{10.1145/3539618.3591666}}


\bibitem[Shen et~al\mbox{.}(2026)]%
        {Shen2026DPFBR}
\bibfield{author}{\bibinfo{person}{Linrui Shen}, \bibinfo{person}{Anchen Li},
  \bibinfo{person}{Xueyan Liu}, \bibinfo{person}{Riting Xia}, {and}
  \bibinfo{person}{Bo Yang}.} \bibinfo{year}{2026}\natexlab{}.
\newblock \showarticletitle{Dual-Channel Personalized Federated Bundle
  Recommendation}. In \bibinfo{booktitle}{\emph{Proceedings of the 2026 IEEE
  International Conference on Acoustics, Speech and Signal Processing}}.
  \bibinfo{pages}{1146--1150}.
\newblock
\href{https://doi.org/10.1109/ICASSP55912.2026.11461267}{doi:\nolinkurl{10.1109/ICASSP55912.2026.11461267}}


\bibitem[Tao et~al\mbox{.}(2025)]%
        {Tao2025AMCBR}
\bibfield{author}{\bibinfo{person}{Qian Tao}, \bibinfo{person}{Chenghao Liu},
  \bibinfo{person}{Yuhan Xia}, \bibinfo{person}{Yong Xu}, {and}
  \bibinfo{person}{Lusi Li}.} \bibinfo{year}{2025}\natexlab{}.
\newblock \showarticletitle{Adaptive Multi-graph Contrastive Learning for
  Bundle Recommendation}.
\newblock \bibinfo{journal}{\emph{Neural Networks}}  \bibinfo{volume}{181}
  (\bibinfo{year}{2025}), \bibinfo{pages}{106832}.
\newblock
\href{https://doi.org/10.1016/j.neunet.2024.106832}{doi:\nolinkurl{10.1016/j.neunet.2024.106832}}


\bibitem[Wang et~al\mbox{.}(2025)]%
        {Wang2025FedPCL}
\bibfield{author}{\bibinfo{person}{Shanfeng Wang}, \bibinfo{person}{Yuxi Zhou},
  \bibinfo{person}{Xiaolong Fan}, \bibinfo{person}{Jianzhao Li},
  \bibinfo{person}{Zexuan Lei}, {and} \bibinfo{person}{Maoguo Gong}.}
  \bibinfo{year}{2025}\natexlab{}.
\newblock \showarticletitle{Personalized Federated Contrastive Learning for
  Recommendation}.
\newblock \bibinfo{journal}{\emph{IEEE Transactions on Computational Social
  Systems}} \bibinfo{volume}{12}, \bibinfo{number}{5} (\bibinfo{year}{2025}),
  \bibinfo{pages}{2986--3000}.
\newblock
\href{https://doi.org/10.1109/TCSS.2024.3524587}{doi:\nolinkurl{10.1109/TCSS.2024.3524587}}


\bibitem[Wei et~al\mbox{.}(2023)]%
        {Wei2023BundleGT}
\bibfield{author}{\bibinfo{person}{Yinwei Wei}, \bibinfo{person}{Xiaohao Liu},
  \bibinfo{person}{Yunshan Ma}, \bibinfo{person}{Xiang Wang},
  \bibinfo{person}{Liqiang Nie}, {and} \bibinfo{person}{Tat{-}Seng Chua}.}
  \bibinfo{year}{2023}\natexlab{}.
\newblock \showarticletitle{Strategy-aware Bundle Recommender System}. In
  \bibinfo{booktitle}{\emph{Proceedings of the 46th International ACM SIGIR
  Conference on Research and Development in Information Retrieval}}.
  \bibinfo{pages}{1198--1207}.
\newblock
\href{https://doi.org/10.1145/3539618.3591771}{doi:\nolinkurl{10.1145/3539618.3591771}}


\bibitem[Wu et~al\mbox{.}(2021)]%
        {Wu2021FedGNN}
\bibfield{author}{\bibinfo{person}{Chuhan Wu}, \bibinfo{person}{Fangzhao Wu},
  \bibinfo{person}{Yang Cao}, \bibinfo{person}{Yongfeng Huang}, {and}
  \bibinfo{person}{Xing Xie}.} \bibinfo{year}{2021}\natexlab{}.
\newblock \showarticletitle{{FedGNN}: Federated Graph Neural Network for
  Privacy-Preserving Recommendation}.
\newblock \bibinfo{journal}{\emph{arXiv preprint arXiv:2102.04925}}
  (\bibinfo{year}{2021}).
\newblock


\bibitem[Wu et~al\mbox{.}(2022)]%
        {Wu2022FedPerGNN}
\bibfield{author}{\bibinfo{person}{Chuhan Wu}, \bibinfo{person}{Fangzhao Wu},
  \bibinfo{person}{Tao Qi}, \bibinfo{person}{Yongfeng Huang}, {and}
  \bibinfo{person}{Xing Xie}.} \bibinfo{year}{2022}\natexlab{}.
\newblock \showarticletitle{FedPerGNN: A Federated Graph Neural Network
  Framework for Privacy-Preserving Personalization}.
\newblock \bibinfo{journal}{\emph{Nature Communications}} \bibinfo{volume}{13},
  \bibinfo{number}{1} (\bibinfo{year}{2022}), \bibinfo{pages}{3091}.
\newblock
\href{https://doi.org/10.1038/s41467-022-30714-9}{doi:\nolinkurl{10.1038/s41467-022-30714-9}}


\bibitem[Wu et~al\mbox{.}(2024)]%
        {Wu2024DSCBR}
\bibfield{author}{\bibinfo{person}{Chuanjiu Wu}, \bibinfo{person}{Huanhuan
  Yuan}, \bibinfo{person}{Pengpeng Zhao}, \bibinfo{person}{Jianfeng Qu},
  \bibinfo{person}{Victor~S. Sheng}, {and} \bibinfo{person}{Guanfeng Liu}.}
  \bibinfo{year}{2024}\natexlab{}.
\newblock \showarticletitle{Dual-Supervised Contrastive Learning for Bundle
  Recommendation}.
\newblock \bibinfo{journal}{\emph{IEEE Transactions on Computational Social
  Systems}} \bibinfo{volume}{11}, \bibinfo{number}{3} (\bibinfo{year}{2024}),
  \bibinfo{pages}{3955--3966}.
\newblock
\href{https://doi.org/10.1109/TCSS.2023.3331255}{doi:\nolinkurl{10.1109/TCSS.2023.3331255}}


\bibitem[Xian et~al\mbox{.}(2026)]%
        {Xian2026FedHoG}
\bibfield{author}{\bibinfo{person}{Zihong Xian}, \bibinfo{person}{Enyue Yang},
  \bibinfo{person}{Weike Pan}, {and} \bibinfo{person}{Zhong Ming}.}
  \bibinfo{year}{2026}\natexlab{}.
\newblock \showarticletitle{{FedHoG}: Federated Homogeneous Graph Neural
  Network for Privacy-Preserving Recommendation}.
\newblock \bibinfo{journal}{\emph{ACM Transactions on Information Systems}}
  \bibinfo{volume}{44}, \bibinfo{number}{3}, Article \bibinfo{articleno}{65}
  (\bibinfo{year}{2026}), \bibinfo{numpages}{34}~pages.
\newblock
\href{https://doi.org/10.1145/3787468}{doi:\nolinkurl{10.1145/3787468}}


\bibitem[Zhang et~al\mbox{.}(2023)]%
        {Zhang2023PFedRec}
\bibfield{author}{\bibinfo{person}{Chunxu Zhang}, \bibinfo{person}{Guodong
  Long}, \bibinfo{person}{Tianyi Zhou}, \bibinfo{person}{Peng Yan},
  \bibinfo{person}{Zijian Zhang}, \bibinfo{person}{Chengqi Zhang}, {and}
  \bibinfo{person}{Bo Yang}.} \bibinfo{year}{2023}\natexlab{}.
\newblock \showarticletitle{Dual Personalization on Federated Recommendation}.
  In \bibinfo{booktitle}{\emph{Proceedings of the Thirty-Second International
  Joint Conference on Artificial Intelligence}}. \bibinfo{pages}{4558--4566}.
\newblock
\href{https://doi.org/10.24963/ijcai.2023/507}{doi:\nolinkurl{10.24963/ijcai.2023/507}}


\bibitem[Zhang et~al\mbox{.}(2024)]%
        {Zhang2024GPFedRec}
\bibfield{author}{\bibinfo{person}{Chunxu Zhang}, \bibinfo{person}{Guodong
  Long}, \bibinfo{person}{Tianyi Zhou}, \bibinfo{person}{Zijjian Zhang},
  \bibinfo{person}{Peng Yan}, {and} \bibinfo{person}{Bo Yang}.}
  \bibinfo{year}{2024}\natexlab{}.
\newblock \showarticletitle{{GPFedRec}: Graph-Guided Personalization for
  Federated Recommendation}. In \bibinfo{booktitle}{\emph{Proceedings of the
  30th ACM SIGKDD Conference on Knowledge Discovery and Data Mining}}.
  \bibinfo{pages}{4131--4142}.
\newblock
\href{https://doi.org/10.1145/3637528.3671702}{doi:\nolinkurl{10.1145/3637528.3671702}}


\bibitem[Zhang et~al\mbox{.}(2026)]%
        {Zhang2024FedCA}
\bibfield{author}{\bibinfo{person}{Honglei Zhang}, \bibinfo{person}{Haoxuan
  Li}, \bibinfo{person}{Jundong Chen}, \bibinfo{person}{Sen Cui},
  \bibinfo{person}{Kunda Yan}, \bibinfo{person}{Abudukelimu Wuerkaixi},
  \bibinfo{person}{Xin Zhou}, \bibinfo{person}{Zhiqi Shen}, {and}
  \bibinfo{person}{Yidong Li}.} \bibinfo{year}{2026}\natexlab{}.
\newblock \showarticletitle{Beyond Similarity: Personalized Federated
  Recommendation with Composite Aggregation}.
\newblock \bibinfo{journal}{\emph{ACM Transactions on Information Systems}}
  \bibinfo{volume}{44}, \bibinfo{number}{2} (\bibinfo{year}{2026}),
  \bibinfo{pages}{1--28}.
\newblock
\href{https://doi.org/10.1145/3779442}{doi:\nolinkurl{10.1145/3779442}}


\bibitem[Zhao et~al\mbox{.}(2022)]%
        {Zhao2022MIDGN}
\bibfield{author}{\bibinfo{person}{Pengyu Zhao}, \bibinfo{person}{Kecheng
  Xiao}, \bibinfo{person}{Yuanxing Zhang}, \bibinfo{person}{Kaigui Bian}, {and}
  \bibinfo{person}{Wei Yan}.} \bibinfo{year}{2022}\natexlab{}.
\newblock \showarticletitle{Multi-view Intent Disentangle Graph Networks for
  Bundle Recommendation}. In \bibinfo{booktitle}{\emph{Proceedings of the 36th
  AAAI Conference on Artificial Intelligence}}. \bibinfo{pages}{4379--4387}.
\newblock


\bibitem[Zhu et~al\mbox{.}(2023)]%
        {Zhu2022CLBR}
\bibfield{author}{\bibinfo{person}{Shixuan Zhu}, \bibinfo{person}{Qi Shen},
  \bibinfo{person}{Chuan Cui}, \bibinfo{person}{Yu Ji}, \bibinfo{person}{Yiming
  Zhang}, \bibinfo{person}{Zhenwei Dong}, {and} \bibinfo{person}{Zhihua Wei}.}
  \bibinfo{year}{2023}\natexlab{}.
\newblock \showarticletitle{Data-Augmented Counterfactual Learning for Bundle
  Recommendation}. In \bibinfo{booktitle}{\emph{Database Systems for Advanced
  Applications: DASFAA 2023 International Workshops}}.
  \bibinfo{pages}{314--330}.
\newblock
\href{https://doi.org/10.1007/978-3-031-35415-1_22}{doi:\nolinkurl{10.1007/978-3-031-35415-1_22}}


\end{thebibliography}

\end{document}